\documentclass[showpacs,showkeys,preprintnumbers,amssymb,prapplied,superscriptaddress,twocolumn]{revtex4-2}
\usepackage{bm}
\usepackage{tabularray}
\usepackage{amsmath,graphicx,array,float,amsthm,amssymb}
\usepackage{tikz,color,fullpage,epsf,multirow}
\usepackage[colorlinks={true}]{hyperref}
\hypersetup{colorlinks=true,linkcolor=blue,citecolor=blue,urlcolor=blue}
\usepackage{amsmath,graphicx,verbatimbox,array,float}
\usepackage{indentfirst,orcidlink}

\makeatletter
\renewcommand{\p@subsection}{}
\makeatother
\usepackage{braket}
\usepackage{pstricks}
\usepackage{diagbox}
\usepackage{amssymb}
\usepackage[percent]{overpic}
\usepackage{bbold,soul}

\begin{document}
\title{Spectral and temporal optimization of quantum key distribution in optical fibers with bidirectional classical traffic}

\author{Maciej Wiśniewski~\!\!\orcidlink{0009-0008-1262-5186}}\email{u55121@sdr.wat.edu.pl}
\affiliation{Institute of Optoelectronics, Military University of Technology, ul. gen. Sylwestra Kaliskiego 2, 00-908 Warsaw, Poland}

\author{Artur Czerwinski~\!\!\orcidlink{0000-0003-0625-8339}}\email{aczerwin@umk.pl}
\affiliation{Institute of Physics, Faculty of Physics, Astronomy and Informatics, Nicolaus Copernicus University in Torun, ul. Grudziadzka 5, 87-100 Torun, Poland}

\begin{abstract}
Sharing optical fibers with classical traffic requires quantum key distribution (QKD) systems to balance signal acceptance against background noise. We develop an analytical framework for optimizing the spectral and temporal properties of single-photon QKD in the presence of spontaneous Raman scattering, channel crosstalk, and detector dark counts. We identify a scaling property that reduces the joint optimization of the photon spectral width, optical filter bandwidth, and detection window duration to a one-dimensional maximization. We further derive analytical bounds on the maximum QKD transmission distance in the presence of Gaussian timing jitter and establish a criterion for selecting the optical filter bandwidth. We numerically investigate quantum channels at 1548~nm and 1310~nm coexisting with bidirectional classical signals at 1550~nm. Under ideal timing conditions and 90~dB channel isolation, joint optimization extends the maximum QKD distance relative to fixed settings by an average of 33.8\% and 57.7\% at 1548~nm and 1310~nm, respectively, over five classical launch powers ranging from 0.1 to 10~mW. A suitably selected fixed filter reproduces the fully optimized transmission distances to within 1~km when the remaining two parameters are optimized. By combining the analytical condition for a positive secret-key yield with the classical receiver sensitivity, we determine the regions of feasible coexistence and identify the regime in which Raman scattering limits the benefits of improved channel isolation. These results provide quantitative design criteria for spectral filtering, temporal selection, and channel isolation in shared-fiber quantum and classical communication systems.
\end{abstract}

\maketitle

\section{Introduction}
\label{sec:introduction}

Quantum key distribution (QKD) enables distant users to establish shared secret keys through the transmission of quantum states and authenticated classical communication \cite{Pirandola2020,Nielsen2000}. Its security can be established without assumptions about an adversary's computational resources, provided that the physical implementation satisfies the assumptions underlying the security analysis \cite{ShorPreskill2000}. The first QKD protocol, introduced by Bennett and Brassard in 1984 and known as BB84, uses polarization-encoded quantum states \cite{BB84,BB84v2}. Its subsequent experimental implementation demonstrated the practical feasibility of QKD protocols \cite{Bennett1992}.

Translating the theoretical advantages of QKD into a practical communication service requires integration with existing optical infrastructure \cite{townsend1994design,townsend1997quantum,townsend1998experimental}. Allocating a dedicated fiber to each quantum link can increase deployment costs and limit network connectivity, whereas sharing fibers with conventional data channels offers a route toward broader access to quantum-secured communication. Such integration requires dedicated analysis of the coexistence of classical and quantum signals within the same transmission medium \cite{kumar2015coexistence,lasota2025quantum}.

Wavelength-division multiplexing (WDM) provides a natural framework for such integration by assigning quantum and classical signals to different spectral channels \cite{delange1970wide}. Early experiments demonstrated simultaneous QKD and conventional data transmission over installed fiber \cite{Townsend1997}. Subsequent work established coexistence with encrypted gigabit communication and investigated the effects of wavelength allocation and optical filtering \cite{eraerds2010quantum}. Temporal filtering further improved noise rejection, enabling high-bit-rate QKD alongside bidirectional classical data traffic \cite{patel2012coexistence}. To facilitate the coexistence of QKD and full-power classical data traffic in gigabit passive optical networks, Fr{\"o}hlich et al. introduced a dual-feeder architecture that mitigates splitter-induced Raman noise imbalances and supports up to 128 users over standard infrastructure \cite{frohlich2015quantum}. These developments established that shared fiber for classical-quantum WDM is feasible, while also showing that its performance depends on how the receiver distinguishes weak quantum signals from the background produced by classical transmission \cite{ciurana2014quantum,bahrami2020quantum}.

Two relevant physical effects causing this background noise are spontaneous Raman scattering and direct leakage through imperfect wavelength-selective components. Raman scattering transfers a small fraction of the classical optical power to other frequencies, including those admitted by the quantum receiver \cite{eraerds2010quantum,valivarthi2019measurement,lasota2025quantum,gardiner1989introduction}. Both co-propagating and counter-propagating classical fields can therefore contribute Raman photons at the quantum detection terminal
\cite{eraerds2010quantum,lasota2025quantum}. Direct WDM crosstalk has a different origin: finite isolation permits residual classical light to enter the quantum detection path without frequency conversion \cite{einarsson1997principles}. The resulting detection events compete with the attenuated quantum signal and increase the quantum bit error rate. Their impact depends on classical power, propagation direction, wavelength allocation, and the spectral and temporal acceptance of the receiver.

Spectral filtering and temporal selection must be considered together because they act on the same optical wave packet. A narrower spectral filter rejects more broadband noise, but it can also reduce signal transmission and increase the temporal duration of the transmitted photon. Conversely, shortening the detection window suppresses stationary background counts while discarding part of the signal arrival-time distribution. The relevant objective is therefore the secret-key yield obtained from the accepted events, rather than signal transmission or noise rejection considered separately. Experimental work on ultrafast optical gating has demonstrated the considerable noise tolerance available through selective temporal acceptance \cite{Bouchard2021}.

This balance also appears in quantum communication tasks involving entangled photons. Thomas et al. \cite{Thomas2026} investigated source and filter parameters for entangled-photon applications in the presence of noise, including Raman scattering from classical signals
sharing the transmission fibers. Their analysis and experiments showed that filtering affects not only the admitted background but also photon-pair transmission and the properties relevant to multiphoton interference. Although prepare-and-measure QKD involves a different
measurement objective, this work illustrates the broader need to select source and receiver parameters according to the quantum task being performed.

For prepare-and-measure QKD with bidirectional classical traffic, Lasota et al. \cite{lasota2025quantum} examined O-band and C-band operation in the context of QKD as a service. Their study included optimization of the photon spectral width and detection-window duration, demonstrating the importance of treating these parameters jointly. Building on this approach, a useful design question is how the preferred source spectrum and temporal window change when the receiver filter width is varied. In particular, preserving a fixed fraction of the signal within the detection window imposes a constraint that need not maximize the secret-key yield under every noise condition.
 
Wavelength selection introduces an additional competition. For conventional telecom fibers, C-band operation benefits from lower attenuation, whereas placing the quantum channel in the O band can reduce Raman contamination from C-band classical traffic \cite{eraerds2010quantum,lasota2025quantum}. The preferred configuration consequently depends on the balance between signal loss and admitted noise. Since filtering changes both quantities, a comparison between wavelength bands should account for the source and receiver settings used in each configuration. Likewise, the classical-power constraint must be stated explicitly: fixing the launch power and fixing the received power lead to different distance dependences of the Raman background.

In this work, we analyze a single-photon prepare-and-measure QKD link sharing a single-mode fiber with bidirectional classical communication. The theoretical model, described in Section~
\ref{sec:qkd_classical_noise}, includes forward and backward spontaneous Raman scattering, forward and backward WDM crosstalk, a Gaussian spectral response, and a finite detection window. We calculate the signal transmission and temporal acceptance from the filtered photon wave packet and evaluate the Raman contribution using the integrated power transmission of the Gaussian filter. The QKD model is then examined analytically in Section~\ref{analyticalinvest} to determine lower and upper bounds.

Section~\ref{sectionresults} investigates the performance of QKD at 1548~nm and 1310~nm in the presence of bidirectional classical transmission at 1550~nm. By comparing fixed source and receiver settings with constrained and joint optimization of the photon spectral width, detection window, and optical filter bandwidth, we quantify the gains in secret-key yield and maximum QKD distance. We assess the dependence on wavelength and classical launch power, including when a suitable fixed filter approaches the transmission range obtained with full optimization. Finally, we combine the QKD limits on classical launch power and transmission distance with the classical receiver sensitivity across different isolation levels, identifying the operating regions that support simultaneous quantum and classical communication within the adopted model.

\section{Mathematical model of QKD in the presence of classical-channel noise}
\label{sec:qkd_classical_noise}

We consider a prepare-and-measure QKD system in which quantum and classical optical signals propagate through the same single-mode fiber of length $L$, which is a similar design to the one from Ref.~\cite{lasota2025quantum}. Alice encodes information in single-photon states centered at wavelength $\lambda_q$, while a classical channel with launch power $P_{\mathrm{in}}$ operates at wavelength $\lambda_c$. At Bob's terminal, wavelength-selective components separate the quantum and classical channels. Imperfect channel isolation and spontaneous Raman scattering nevertheless introduce background photons into the quantum receiver. The impact of such noise has been previously studied, for example, in the context of quantum state tomography \cite{czerwinski2024quantum}.

The model combines fiber attenuation, Gaussian spectral filtering, temporal selection, and noise-induced detection events. Optical noise contributions are added at the power level, assuming that their relative phases do not produce persistent interference terms. The classical field is treated as undepleted, and the Raman contribution is assumed to depend linearly on the classical launch power. Chromatic dispersion, detector timing jitter, afterpulsing, and detector dead time are neglected in the present formulation. Each quantum transmission contains one photon, and the temporal and spectral envelopes are assumed to be independent of the encoded logical state.

\subsection{Fiber transmission and Gaussian spectral response}
\label{subsec:gaussian_response}

Let $\alpha_q$ denote the fiber attenuation coefficient at the quantum wavelength, expressed in decibels per unit length. The corresponding channel transmittance is
\begin{equation}
    T_q(L)
    =
    10^{-\alpha_q L/10}
    =
    e^{-a_q L},
    \qquad
    a_q=\frac{\ln 10}{10}\alpha_q,
    \label{eq:qkd_fiber_transmission}
\end{equation}
where $a_q$ is the attenuation coefficient in inverse length units. Analogously, the classical-channel transmittance is $T_c(L)=e^{-a_cL}$.

We introduce the angular-frequency detuning
\begin{equation}
    \Omega=\omega-\omega_q,
    \qquad
    \omega_q=\frac{2\pi c}{\lambda_q},
\end{equation}
where $c$ is the speed of light in vacuum. The normalized spectral amplitude of the incident quantum photon is taken to be
\begin{equation}
    \widetilde{\phi}(\Omega)
    =
    \frac{1}{(\pi\sigma^2)^{1/4}}
    \exp\left(-\frac{\Omega^2}{2\sigma^2}\right),
    \label{eq:qkd_initial_spectrum}
\end{equation}
where the normalization condition reads
\begin{equation}
     \int_{-\infty}^{\infty}
    \left|\widetilde{\phi}(\Omega)\right|^2
    \,\mathrm{d}\Omega=1.
\end{equation}
Here $\sigma$ is an amplitude-width parameter with units of angular frequency. With this convention, the variance of the spectral probability density is $\sigma^2/2$.

The effective spectral amplitude response of Bob's receiver is Gaussian:
\begin{equation}
    f(\Omega)
    =
    \exp\left(-\frac{\Omega^2}{2\sigma_f^2}\right).
    \label{eq:qkd_gaussian_filter}
\end{equation}
Consequently, its power transmission is
\begin{equation}
    F(\Omega)
    =
    |f(\Omega)|^2
    =
    \exp\left(-\frac{\Omega^2}{\sigma_f^2}\right).
    \label{eq:qkd_filter_power}
\end{equation}
The distinction between amplitude and power transmission is essential when evaluating both the transmitted quantum state and the accepted noise power.

The probability that an incident quantum photon passes the spectral filter is computed as \cite{lasota2025quantum}
\begin{equation}
\begin{aligned}
    p_f &=\int_{-\infty}^{\infty}
    \left|\widetilde{\phi}(\Omega)f(\Omega)\right|^2
    \,\mathrm{d}\Omega 
    \\&
    =  \frac{\sigma_f}{\sqrt{\sigma^2+\sigma_f^2}}.
\end{aligned}
\label{eq:qkd_filter_probability_integral}
\end{equation}
The same result can be obtained by introducing the effective spectral width
\begin{equation}
    \frac{1}{\sigma_{\mathrm{eff}}^2}
    =
    \frac{1}{\sigma^2}
    +
    \frac{1}{\sigma_f^2}
    \hspace{0.2cm}\rightarrow\hspace{0.2cm}
    \sigma_{\mathrm{eff}}
    =
    \frac{\sigma\sigma_f}
    {\sqrt{\sigma^2+\sigma_f^2}},
    \label{eq:qkd_effective_spectral_width}
\end{equation}
which allows us to define 
\begin{equation}
    p_f
    :=
    \frac{\sigma_{\mathrm{eff}}}{\sigma}
    =
    \frac{\sigma_f}{\sqrt{\sigma^2+\sigma_f^2}}.
    \label{eq:qkd_filter_probability}
\end{equation}

Conditioned on transmission through the filter, the normalized effective spectral amplitude becomes
\begin{equation}
    \widetilde{\phi}_f(\Omega)
    =
    \frac{\widetilde{\phi}(\Omega)f(\Omega)}{\sqrt{p_f}}
    =
    \frac{1}{(\pi\sigma_{\mathrm{eff}}^2)^{1/4}}
    \exp\left(
        -\frac{\Omega^2}{2\sigma_{\mathrm{eff}}^2}
    \right).
    \label{eq:qkd_filtered_spectrum}
\end{equation}
Thus, spectral filtering changes both the photon transmission probability and the temporal envelope of the transmitted state.

\subsection{Temporal selection and signal detection}
\label{subsec:temporal_selection}

Using the unitary Fourier-transform convention, the temporal envelope of the filtered photon is
\begin{equation}
    \phi_f(t)
    =
    \frac{1}{\sqrt{2\pi}}
    \int_{-\infty}^{\infty}
    \widetilde{\phi}_f(\Omega)e^{-i\Omega t}
    \,\mathrm{d}\Omega.
    \label{eq:qkd_fourier_transform}
\end{equation}
The time coordinate is measured relative to the expected arrival time at Bob. The carrier phase is omitted because it does not affect the arrival-time probability density. For the Gaussian spectrum,
\begin{equation}
    \phi_f(t)
    =
    \left(\frac{\sigma_{\mathrm{eff}}^2}{\pi}\right)^{1/4}
    \exp\left(-\frac{\sigma_{\mathrm{eff}}^2t^2}{2}\right),
\end{equation}
and therefore
\begin{equation}
    |\phi_f(t)|^2
    =
    \frac{\sigma_{\mathrm{eff}}}{\sqrt{\pi}}
    \exp\left(-\sigma_{\mathrm{eff}}^2t^2\right).
    \label{eq:qkd_arrival_distribution}
\end{equation}

Bob accepts detections within a temporal window of duration $\tau$, centered at the expected signal arrival time. This temporal selection is distinct from the Gaussian spectral response. The conditional probability of arrival within the accepted window is
\begin{equation}
    p_d
    =
    \int_{-\tau/2}^{\tau/2}
    |\phi_f(t)|^2
    \,\mathrm{d}t
    =
    \operatorname{erf}\left(
        \frac{\sigma_{\mathrm{eff}}\tau}{2}
    \right).
    \label{eq:qkd_temporal_probability}
\end{equation}

Let $\eta_q$ denote the probability of detecting a signal photon after it has passed the spectral filter and arrived within the accepted window. This factor may include detector quantum efficiency and frequency-independent receiver losses, but excludes the fiber transmission and Gaussian filtering already accounted for explicitly. The probability of detecting the transmitted signal photon is then \cite{lasota2025quantum}
\begin{equation}
    s
    =
    \eta_q T_q(L)p_f p_d.
    \label{eq:qkd_signal_probability}
\end{equation}
Equivalently, we can write
\begin{equation}
    s
    =
    \eta_q e^{-a_qL}
    \frac{\sigma_f}{\sqrt{\sigma^2+\sigma_f^2}}
    \operatorname{erf}\left(
        \frac{\sigma\sigma_f\tau}
        {2\sqrt{\sigma^2+\sigma_f^2}}
    \right).
    \label{eq:qkd_signal_probability_explicit}
\end{equation}
The ideal-efficiency limit $\eta_q=1$ gives the signal-detection probability used in the most optimistic model.

A narrower spectral response suppresses out-of-band noise but also decreases $p_f$ and broadens the temporal envelope. A shorter detection window reduces stationary background counts but decreases $p_d$. These competing effects must be included simultaneously when selecting the receiver parameters.

\subsection{Forward Raman scattering}
\label{subsec:forward_raman}

We assume that classical signals propagate in both directions in the fiber. Let
$\rho_R(\lambda_c,\lambda)$ denote the effective forward Raman scattering coefficient per unit fiber length and per unit wavelength. It includes coupling into the guided mode collected by the receiver. Its normalization is defined such that a fiber segment of length $\mathrm{d}z$, illuminated by classical power $P_c(z)$, generates forward Raman power
\begin{equation}
    \mathrm{d}P_R
    =
    P_c(z)\rho_R(\lambda_c,\lambda)
    \,\mathrm{d}z\,\mathrm{d}\lambda
\end{equation}
in a wavelength interval $\mathrm{d}\lambda$.

The classical power at position $z$ is
\begin{equation}
    P_c(z)=P_{\mathrm{in}}e^{-a_cz}.
\end{equation}
A Raman photon generated at $z$ and wavelength $\lambda$ must subsequently propagate over the remaining distance $L-z$. Before receiver filtering, the Raman power spectral density at Bob is consequently
\begin{equation}
    S_R^{\mathrm{out}}(\lambda)
    =
    P_{\mathrm{in}}\rho_R(\lambda_c,\lambda)
    \int_0^L
    e^{-a_cz}e^{-a(\lambda)(L-z)}
    \,\mathrm{d}z.
    \label{eq:qkd_raman_spectral_density}
\end{equation}

Define the Gaussian power response in wavelength coordinates by
\begin{equation}
    F_\lambda(\lambda)
    =
    \exp\left[
        -\frac{
        \left(2\pi c/\lambda-\omega_q\right)^2
        }{\sigma_f^2}
    \right].
\end{equation}
If $\mathcal{B}_q$ denotes the optical band admitted by the quantum-channel receiver, the Raman power transmitted through the Gaussian filter is
\begin{equation}
    P_R^{\mathrm{for}}
    =
    \int_{\mathcal{B}_q}
    S_R^{\mathrm{out}}(\lambda)F_\lambda(\lambda)
    \,\mathrm{d}\lambda.
    \label{eq:qkd_filtered_raman_power}
\end{equation}

For a sufficiently narrow quantum passband, the Raman coefficient and attenuation can be evaluated at $\lambda_q$. Introducing the equivalent noise bandwidth
\begin{equation}
    \Delta\lambda_{\mathrm{eff}}
    =
    \int_{\mathcal{B}_q}
    F_\lambda(\lambda)
    \,\mathrm{d}\lambda,
\end{equation}
we obtain \cite{eraerds2010quantum}
\begin{equation}
    P_R^{\mathrm{for}}
    \simeq
    P_{\mathrm{in}}
    \rho_R(\lambda_c,\lambda_q)
    \Delta\lambda_{\mathrm{eff}}
    \mathcal{L}_R(L),
    \label{eq:qkd_raman_power}
\end{equation}
where
\begin{equation}
    \mathcal{L}_R(L)
    =
    \begin{cases}
        \displaystyle
        \frac{e^{-a_qL}-e^{-a_cL}}{a_c-a_q},
        & a_c\neq a_q,\\[2mm]
        Le^{-a_qL},
        & a_c=a_q.
    \end{cases}
    \label{eq:qkd_raman_length}
\end{equation}
In particular, when the classical and Raman photons experience approximately equal attenuation \cite{eraerds2010quantum}
\begin{equation}
    P_R^{\mathrm{for}}
    \simeq
    P_{\mathrm{in}}
    \rho_R(\lambda_c,\lambda_q)
    \Delta\lambda_{\mathrm{eff}}
    Le^{-a_qL}.
    \label{eq:qkd_raman_equal_attenuation}
\end{equation}

Using the narrowband wavelength conversion gives \cite{lasota2025quantum}
\begin{equation}
    \Delta\lambda_{\mathrm{eff}}
    \simeq
    \frac{\lambda_q^2 \sigma_f}{2\pi c}.
    \label{eq:qkd_gaussian_noise_bandwidth}
\end{equation}
This bandwidth is an integral of the power response and should not be identified with its full width at half maximum.

\subsection{Backward Raman scattering}
\label{subsec:backward_raman}

For a classical signal propagating in the direction opposite to the quantum signal, backward-scattered Raman photons reach Bob at the classical launch end. Taking $z$ as the distance from Bob, the classical field and the returning Raman photons experience attenuation over the same distance $z$. Assuming the same effective Raman coefficient for both scattering directions, the filtered backward Raman power is
\begin{equation}
\begin{aligned}
    P_R^{\mathrm{back}}
   & \simeq
    P_{\mathrm{in}}\rho_R(\lambda_c,\lambda_q)
    \Delta\lambda_{\mathrm{eff}}
    \int_0^L e^{-(a_c+a_q)z}\,\mathrm{d}z
   \\& =
    P_{\mathrm{in}}\rho_R(\lambda_c,\lambda_q)
    \Delta\lambda_{\mathrm{eff}}
\frac{1-e^{-(a_c+a_q)L}}{a_c+a_q}.
\end{aligned}
    \label{eq:qkd_backward_raman}
\end{equation}
Here $P_{\mathrm{in}}$ refers to the classical power launched from Bob's end. For equal attenuation coefficients,
$a_c=a_q=a$, this reduces to \cite{eraerds2010quantum}
\begin{equation}
    P_R^{\mathrm{back}}
    \simeq
    P_{\mathrm{in}}e^{-aL}
    \frac{\sinh(aL)}{a}
    \rho_R(\lambda_c,\lambda_q)
    \Delta\lambda_{\mathrm{eff}},
\end{equation}
where $P_{\mathrm{in}}e^{-aL}$ is the classical power received at the opposite fiber end.

\subsection{Classical-channel crosstalk}
\label{subsec:classical_crosstalk}

Finite isolation of the wavelength-selective components allows a fraction of the classical optical power to reach the quantum detection path \cite{agrawal2005lightwave}. Let $\xi_{\mathrm{for}}$ be the effective power leakage coefficient for the forward crosstalk, defined relative to the classical power at the fiber output. The corresponding forward crosstalk power at the detection plane is
\begin{equation}
P_X^{\mathrm{for}}=\xi_{\mathrm{for}} P_{\mathrm{in}}e^{-a_cL}.
    \label{eq:qkd_crosstalk_power}
\end{equation}
If the effective isolation denoted by  $I_{\mathrm{for}}$ is specified in decibels, then
\begin{equation} \label{eq:qkd_crosstalk_isolation}
    \xi_{\mathrm{for}}=10^{-I_{\mathrm{for}}/10}.
\end{equation}
The coefficient $\xi_{\mathrm{for}}$ must refer to the complete optical path included in the model.

For bidirectional classical transmission, leakage from the
counter-propagating classical channel may also contribute
to the background at Bob. Unlike the co-propagating signal,
this field is launched locally at Bob's terminal. Its
contribution depends on local transmitter-to-receiver
isolation and on any classical light returned by reflections
or elastic backscattering. We therefore write
\begin{equation}
P_X^{\mathrm{back}}=\xi_{\mathrm{back}} P_{\mathrm{in}}.    \label{eq:qkd_bidirectional_crosstalk}
\end{equation}
The effective coefficient $\xi_{\mathrm{back}}$ accounts
for the optical paths coupling Bob's classical transmitter
to his quantum detection plane, including receiver filtering.
For purely local leakage, it can be approximated by a
length-independent coefficient. It is generally distinct
from $\xi_{\mathrm{for}}$.

The total optical background power is then
\begin{equation}
    P_{\mathrm{bg}}
    =
    P_R^{\mathrm{for}}
    +
    P_R^{\mathrm{back}}
    +
    P_X^{\mathrm{for}}
    +
    P_X^{\mathrm{back}}.
    \label{eq:qkd_background_power}
\end{equation}
All contributions are evaluated at the same detection plane.
The crosstalk terms retain their respective classical
wavelengths, whereas the admitted Raman contributions are
centered near the quantum wavelength.

\subsection{Background photon statistics}
\label{subsec:background_statistics}

The Raman power admitted by the quantum passband corresponds approximately to the photon flux
\begin{equation}
    \Phi_R^\mathrm{for} \simeq
    \frac{P_R^\mathrm{for}\lambda_q}{hc} \hspace{0.35cm}\text{and}\hspace{0.35cm}     \Phi_R^\mathrm{back} \simeq
    \frac{P_R^\mathrm{back}\lambda_q}{hc},
    \label{eq:qkd_raman_flux}
\end{equation}
where $h$ is Planck's constant.

Imperfect WDM isolation allows a fraction of the classical signal to enter the quantum receiver port without changing its optical frequency. Consequently, direct leakage from
a narrow classical channel remains centered at $\lambda_c$, even though it reaches the quantum detection path. Its photon flux due to channel crosstalk is therefore
\begin{equation}
    \Phi_X^\mathrm{for} 
    \simeq
    \frac{P_X^\mathrm{for} \lambda_c}{hc} 
\hspace{0.35cm}\text{and}\hspace{0.35cm}     \Phi_X^\mathrm{back} 
    \simeq
    \frac{P_X^\mathrm{back} \lambda_c}{hc}.
    \label{eq:qkd_crosstalk_flux}
\end{equation}


For stationary background illumination, the mean number of detected background photons within one temporal window $\tau$ is
\begin{equation}
    \nu =
    \tau\left(
        \eta_q (\Phi_R^\mathrm{for}+\Phi_R^\mathrm{back}+ \Phi_X^\mathrm{for}+\Phi_X^\mathrm{back})+ 2d 
    \right).
    \label{eq:qkd_mean_background}
\end{equation}
where $d$ denotes a dark-count rate of the detector.  In a standard BB84 setup, Bob uses two single-photon detectors per basis (one for bit 0, one for bit 1), which doubles the dark count rate \(d\).

The signal probability $p_d$ is not applied to stationary background photons. Instead, their mean accepted number is proportional to the window duration $\tau$, as expressed by Eq.~\eqref{eq:qkd_mean_background}.

We approximate the detected background as a stationary Poisson process, independent of the signal-detection event. This is an explicit statistical assumption; it is not determined by the mean optical power alone. In particular, the approximation neglects resolvable photon bunching and classical intensity fluctuations within the detection window. The probability of detecting $k$ background photons is
\begin{equation}
    p_k^{\mathrm{bg}}
    =
    \frac{\nu^k}{k!}e^{-\nu}.
    \label{eq:qkd_poisson_background}
\end{equation}
Hence,
\begin{equation}
    p_0^{\mathrm{bg}}=e^{-\nu},
    \qquad
    p_1^{\mathrm{bg}}=\nu e^{-\nu}.
    \label{eq:qkd_zero_one_background}
\end{equation}

These expressions can also be obtained from a uniform-arrival model based on the Bernoulli scheme. Conditional on a fixed integer number $N$ of background events occurring independently within a reference interval $T_0$, the probabilities of zero and one event within a subinterval of duration $\tau$ are
\begin{equation}
\begin{aligned}
  &  p_0^{\mathrm{bg}}(N)
    =
    \left(1-\frac{\tau}{T_0}\right)^N,\\&
    p_1^{\mathrm{bg}}(N)
    =
    N\frac{\tau}{T_0}
    \left(1-\frac{\tau}{T_0}\right)^{N-1}.
\end{aligned}
\end{equation}
Taking $N\rightarrow\infty$ and $\tau/T_0\rightarrow0$ at fixed
$N\tau/T_0=\nu$ gives Eq.~\eqref{eq:qkd_zero_one_background}. In our model, we take $T_0= 1$ s, $N = \eta_q (\Phi_R^\mathrm{for}+\Phi_R^\mathrm{back}+ \Phi_X^\mathrm{for}+\Phi_X^\mathrm{back})+ 2d $, and assume that $\tau \ll 1$ s.
 
\subsection{Accepted events and quantum bit error rate}
\label{subsec:acceptance_qber}

We first consider an idealized event-selection rule that retains exactly one detected photon in a temporal window. Under this rule, an accepted event arises from either a detected signal photon with no detected background photons, or exactly one detected background photon when the signal is not detected. Events containing multiple detected photons are rejected. This rule requires photon-number resolution or an equivalent validated selection procedure; it is not identical to accepting one click from a threshold detector.

Let $q$ denote the probability that Alice and Bob select compatible bases. For unbiased BB84 basis choices, $q=1/2$ \cite{BB84v2}. The accepted, sifted-event probability per emitted signal photon is
\begin{equation}
    p_{\mathrm{acc}}=q\left[
        s p_0^{\mathrm{bg}}+(1-s)p_1^{\mathrm{bg}}
    \right].
    \label{eq:qkd_acceptance_general}
\end{equation}

Assume that a background-only event produces a uniformly random logical bit, independently of Alice's preparation. Its error probability is therefore $1/2$. Let $e_s$ denote the intrinsic error probability of an accepted signal-only event. The probability of an accepted erroneous event is 
\begin{equation}
    p_{\mathrm{err}}=q\left[
        e_s s p_0^{\mathrm{bg}}+\frac{1}{2}(1-s)p_1^{\mathrm{bg}}
    \right].
    \label{eq:qkd_error_probability}
\end{equation}
The quantum bit error rate (QBER) is defined as
\begin{equation}
    Q:= \frac{p_{\mathrm{err}}}{p_{\mathrm{acc}}},  \qquad p_{\mathrm{acc}}>0.
    \label{eq:qkd_qber_general}
\end{equation}

For an otherwise ideal quantum channel, $e_s=0$, giving
\begin{equation}
    Q= \frac{1/2 q(1-s)p_1^{\mathrm{bg}}}
    {p_{\mathrm{acc}}}.
    \label{eq:qkd_qber_ideal}
\end{equation}
In particular, for $q=1/2$ this can be written in the form
\begin{equation}
    Q=\frac{1/4(1-s)p_1^{\mathrm{bg}}}{p_{\mathrm{acc}}}.
    \label{eq:qkd_qber_notes_form}
\end{equation}
The factor $1/4$ combines the probability of compatible basis choices with the probability that a random background bit is incorrect.

\subsection{Asymptotic secret-key yield}
\label{subsec:secret_key_yield}

To connect the detection model to a key-yield estimate, we adopt an asymptotic single-photon BB84 description with basis-independent event selection, implementing the Csisz{\'a}r-Korner formula as a tool for the security analysis \cite{csiszar1978broadcast}. Let $Q_{\mathrm{ph}}$ denote an upper bound on the phase-error rate of the retained key bits, and let $f_{\mathrm{EC}}\geq1$ quantify the inefficiency of error correction relative to the Shannon limit. The corresponding secret-key yield per emitted photon is modeled as \cite{scarani2009security}
\begin{equation}
    K=p_{\mathrm{acc}}
    \left[
        1-h_2(Q_{\mathrm{ph}})
        -f_{\mathrm{EC}}h_2(Q)
    \right]_+,
    \label{eq:qkd_general_key_yield}
\end{equation}
where $[x]_+=\max\{0,x\}$ and
\begin{equation}
    h_2(x)=-x\log_2x-(1-x)\log_2(1-x)
    \label{eq:qkd_binary_entropy}
\end{equation}
is the binary entropy, with $0\log_2 0\equiv0$.

For symmetric bit and phase errors, $Q_{\mathrm{ph}}=Q$, and ideal error correction, $f_{\mathrm{EC}}=1$, Eq.~\eqref{eq:qkd_general_key_yield} reduces to \cite{shor2000simple}
\begin{equation}
    K=p_{\mathrm{acc}}
    \left[1-2h_2(Q)\right]_+.
    \label{eq:qkd_ideal_key_yield}
\end{equation}

The quantity $K$ is measured in secret bits per emitted signal photon. For a source repetition rate $f_{\mathrm{rep}}$, the secret-key rate can be computed as
\begin{equation}
    R_{\mathrm{sec}}=f_{\mathrm{rep}}K,
    \label{eq:qkd_key_rate}
\end{equation}
provided that successive detection windows do not overlap and detector recovery effects remain negligible.

The key-yield expression assumes that the receiver measurement and event-selection procedure satisfy the requirements of the adopted BB84 security analysis. The optical noise calculation supplies expected detection and error statistics; it does not itself establish a phase-error bound or a security proof for arbitrary receiver implementations.

\section{Analytical investigation of the QKD framework}\label{analyticalinvest}

\subsection{Reduction of the spectral and temporal optimization}
\label{subsec:qkd_analytic_reduction}

At fixed fiber length and classical launch power, let $b=\sigma_f$,
$A=\eta_q T_q(L)$, and let $\Phi_X$ and $\Phi_R$ denote the sums of
the forward and backward photon fluxes for each noise mechanism. We assume
that the Raman spectral density is locally constant and that the effective
isolation is independent of $b$. The mean background count is then (cf. Eq.~(\ref{eq:qkd_mean_background})):
\begin{equation}
  \nu=\tau(C+\gamma b),
  \label{eq:qkd_affine_noise}
\end{equation}
where 
\begin{equation}
C=2d+\eta_q\Phi_X\hspace{0.2cm}\text{and}\hspace{0.2cm}
  \gamma=\eta_q\Phi_R/b .
  \label{eq:qkd_affine_noise2}
\end{equation}
Both $C$ and $\gamma$ are independent of $b$. We take $C>0$, $\gamma\geq0$,
and $0<A<1$.

\subsubsection{Positive-yield criterion}

For exactly one detected event, Poisson background counts, and zero intrinsic
signal error, the common factor $e^{-\nu}$ cancels from the error rate, assuming we follow the formulas from Eq.~(\ref{eq:qkd_zero_one_background}). Defining
$\tilde{v}=(1-s)\nu/s$, we obtain
\begin{equation}
\begin{aligned}
  &Q=\frac{\tilde{v}}{2(1+\tilde{v})},\qquad
  K=q e^{-\nu}s\, [H(\tilde{v})]_+,\\&
  H(v)=(1+\tilde{v})[1-2h_2(Q)] .
\end{aligned}
  \label{eq:qkd_reduced_yield}
\end{equation}
Let $Q_\star$ be the root of $h_2(Q_\star)=1/2$ in $(0,1/2)$ and set
$\chi=Q_\star/(1/2-Q_\star)\simeq0.282143$. Then
\begin{equation}
  K>0\quad\Longleftrightarrow\quad
  \mathcal M\equiv\frac{\chi \,s}{(1-s)\nu}>1 .
  \label{eq:qkd_positivity_margin}
\end{equation}
Thus $\mathcal M$ determines the boundary of positive yield. Maximizing it
need not maximize $K$ inside that boundary. On the positive branch,
$H'(\tilde{v})=1+\log_2[Q(1-Q)]<0$, so $K$ increases with $s$ at fixed $\nu$
and decreases with $\nu$ at fixed $s$.

\subsubsection{A restriction on the optimum}

In the absence of timing jitter and dispersion, introduce the dimensionless
variables $r=\sigma/b$ and $x=b\tau/2$. Then
\begin{equation}
  s=\frac{A\,\operatorname{erf}(z)}{\sqrt{1+r^2}},
  \hspace{0.2cm} z=\frac{xr}{\sqrt{1+r^2}},\hspace{0.2cm}
  \nu=2x\left(\gamma+\frac{C}{b}\right).
  \label{eq:qkd_dimensionless_pair}
\end{equation}
The transformation $(\sigma,b,\tau)\mapsto(k\sigma,kb,\tau/k)$,
with $k>1$, preserves both signal acceptance and the mean Raman count.
It reduces the remaining background by a factor $k$. Consequently, a
positive maximum of $K$ cannot lie in the interior of all three parameter
intervals. If only Raman noise were present, the yield would be invariant
under this transformation.

At fixed $x$, the unconstrained optimal ratio $r_0(x)$ is the unique root
in $(0,1)$ of
\begin{equation}
\begin{aligned}
  &r_0^2=g(z_0),\qquad z_0=\frac{xr_0}{\sqrt{1+r_0^2}},\\
  &g(z)=\frac{2z e^{-z^2}}{\sqrt{\pi}\operatorname{erf}(z)}
      =\left[\int_0^1 e^{z^2(1-u^2)}\,\mathrm{d}u\right]^{-1}.
\end{aligned}
  \label{eq:qkd_source_matching}
\end{equation}
Indeed, $\partial\ln s/\partial\ln r=[g(z)-r^2]/(1+r^2)$ at fixed $x$.
The integral representation shows that $g$ decreases
strictly from unity, whereas $r^2$ increases.

For the parameter ranges considered here, $\sigma_{\max}\geq b_{\max}$.
The upper source bound therefore never excludes $r_0$. Increasing $b$ at
fixed $x$ relaxes the lower bound on $r$ and reduces $\nu$. The optimal
settings at each $x$ can thus be reconstructed as
\begin{equation}
\begin{aligned}
 b_x&=\min\{b_{\max},2x/\tau_{\min}\},\qquad \tau_x=2x/b_x,\\
 \sigma_x&=\max\{\sigma_{\min},b_x r_0(x)\}.
\end{aligned}
\label{eq:qkd_scalar_reconstruction}
\end{equation}
Only a scalar maximization over $b_{\min}\tau_{\min}/2\leq x\leq
b_{\max}\tau_{\max}/2$ remains. In particular, every positive optimum
satisfies $b=b_{\max}$ or $\tau=\tau_{\min}$. When $\gamma=0$, increasing
$b$ at fixed $\sigma$ and $\tau$ increases both transmission and temporal
acceptance without increasing $\nu$. This explains the choice $b=b_{\max}$
for the model in which Raman scattering at 1310~nm is neglected.

\subsubsection{Classical power threshold}

Write $C=2d+P_{\mathrm{in}}X$ and $\gamma=P_{\mathrm{in}}Y$,
where $X$ and $Y$ depend on the link but are independent of launch power.
If $X+Yb>0$, the limiting power for any fixed setting is
\begin{equation}
 P_{\mathrm{crit}}=
 \frac{\chi \,s/[(1-s)\tau]-2d}{X+Yb}.
 \label{eq:qkd_analytic_pcrit}
\end{equation}
Positive yield requires $0\leq P_{\mathrm{in}}<P_{\mathrm{crit}}$.
A nonpositive numerator excludes positive yield even in the absence of
classical light. At zero jitter, the same scalar reconstruction gives the
optimized threshold directly by maximizing $P_{\mathrm{crit}}$ over $x$,
provided that a positive threshold exists.

\subsection{Bounds on the transmission distance with timing jitter}
\label{subsec:qkd_analytic_bounds}

We now allow an independent Gaussian error in the recorded arrival time,
with zero mean and standard deviation $j$. For an isolated pulse and a
stationary background, the timing error adds $j^2$ to the signal arrival-time
variance and leaves the mean background count unchanged. With
$w=\sigma_{\mathrm{eff}}$ this gives
\begin{equation}
  p_d(j)=\operatorname{erf}\left(
       \frac{\tau w}{2\sqrt{1+2j^2 w^2}}\right).
  \label{eq:qkd_jitter_extension}
\end{equation}
The scaling in Eq.~\eqref{eq:qkd_dimensionless_pair} no longer preserves
$s$ when $j>0$. We instead bound the largest attainable value of
$\mathcal M$ and construct a feasible setting that approaches this bound.

\subsubsection{Upper bound}

For $z\geq0$,
\begin{equation}
 \operatorname{erf}(z)\leq
 \frac{2z}{\sqrt{\pi}\sqrt{1+2z^2/3}} .
 \label{eq:qkd_erf_bound}
\end{equation}
Both sides vanish at the origin, and the derivative inequality follows
from $e^{-z^2}\leq(1+2z^2/3)^{-3/2}$. Let
$J_\tau^2=j^2+\tau^2/12$. Applying Eq.~\eqref{eq:qkd_erf_bound} gives
\begin{equation}
\begin{aligned}
 \frac{s}{\tau}
 &\leq \frac{A b}{\sqrt{\pi}}
 \frac{r}{\sqrt{(1+r^2)[1+(1+2J_\tau^2 b^2)r^2]}}\\
 &\leq \frac{A b}{\sqrt{\pi}(1+\sqrt{1+2J_\tau^2 b^2})}.
\end{aligned}
\label{eq:qkd_gaussian_envelope}
\end{equation}
The second bound follows by maximizing the first expression over $r>0$.
The maximizing ratio is $(1+2J_\tau^2b^2)^{-1/4}$. The term $\tau^2/12$
arises from the inequality for the rectangular gate. No Gaussian approximation
to the gate is required.

Since $s\leq A$ and the upper bound decreases with $\tau$, set
$J^2=j^2+\tau_{\min}^2/12$ and define
\begin{equation}
 U(b)=
 \frac{b}{(C+\gamma b)(1+\sqrt{1+2J^2b^2})}.
 \label{eq:qkd_bandwidth_envelope}
\end{equation}
For $\gamma>0$, the unconstrained maximum of $U$ is the unique positive
root $b_0$ of
\begin{equation}
 J^2 b_0^4=\frac{C}{\gamma}b_0+
                 \frac{1}{2}\left(\frac{C}{\gamma}\right)^2 .
 \label{eq:qkd_filter_quartic}
\end{equation}
Indeed, $\mathrm{d}\ln U/\mathrm{d}\ln b$ equals
$(1+2J^2b^2)^{-1/2}-\gamma b/(C+\gamma b)$, which decreases through zero
exactly once. For $\gamma b_0\gg C$, the leading balance gives
$b_0\simeq[C/(\gamma J^2)]^{1/3}$. Thus the filter scale depends on the
relative contributions of Raman noise and the background independent of
bandwidth, as well as on the timing resolution.

\subsubsection{Constructive lower bound}

Let $\widehat b$ be $b_0$ restricted to the allowed filter interval, or
$b_{\max}$ if $\gamma=0$. Choose $\widehat\tau=\tau_{\min}$ and restrict
$\widehat b(1+2J^2\widehat b^2)^{-1/4}$ to the allowed source interval to
obtain $\widehat\sigma$. Evaluating the original error function at these
settings gives
\begin{equation}
 \underbrace{\mathcal M(\widehat\sigma,\widehat b,\widehat\tau)}_{\mathcal M_-}
 \leq\max_{\sigma,b,\tau}\mathcal M
 \leq\underbrace{\frac{\chi A}{\sqrt{\pi}(1-A)}U(\widehat b)}_{\mathcal M_+}.
 \label{eq:qkd_cutoff_bracket}
\end{equation}
If $\mathcal M_->1$, the trial setting yields a positive key. If
$\mathcal M_+\leq1$, no admissible setting yields a positive key within
this model. Taking the supremum of the lengths for which each bound exceeds
unity gives $L_-\leq L_{\max}\leq L_+$. The quartic optimizes the upper
bound, while Eq.~\eqref{eq:qkd_cutoff_bracket} quantifies the possible
loss in reach of the trial setting.

\section{Numerical Results and Analysis}
\label{sectionresults}

This section presents the results of a numerical analysis of quantum key distribution performance in the presence of classical signals transmitted through the same optical fiber. Two quantum-channel configurations were considered, operating at wavelengths of 1310~nm and 1548~nm, while the classical channel operated at a wavelength of 1550~nm. The fiber attenuation coefficients were assumed to be $0.2~\mathrm{dB/km}$ at 1548~nm and 1550~nm and $0.35~\mathrm{dB/km}$ at 1310~nm. Based on the Raman scattering measurements reported in \cite{eraerds2010quantum}, the effective Raman scattering coefficient for the 1548~nm quantum channel was set to $\rho_R=1.5\times10^{-9}\,(\mathrm{km}\cdot\mathrm{nm})^{-1}$. For the 1310~nm quantum channel, the Raman scattering contribution was assumed to be negligible.

The model assumed a photon detection efficiency of $\eta=0.1$ and a dark-count rate of $d=50000\ \mathrm{s}^{-1}$ per detector, measured during the operation of a SPAD detector without optical illumination, with a dead time of 100~ns \cite{IDQuantique2021}. Detector timing jitter and hardware limitations associated with the minimum detection window duration were neglected in the calculations, allowing the analysis of $\tau$ values significantly shorter than the temporal resolution of typical commercial SPAD detectors.

In the analyses presented in Sections~\ref{subsec:fixed_parameters}--\ref{subsec:comparative_analysis}, a constant inter-channel crosstalk coefficient of $\xi=\xi_{\mathrm{for}}=\xi_{\mathrm{back}}=10^{-9}$ was assumed, corresponding to an effective optical isolation of 90~dB, according to Eq.~\eqref{eq:qkd_crosstalk_isolation}. The choice of this value was based on the assumption of a high level of optical isolation between the quantum and classical channels. The feasibility of achieving such or higher levels of inter-channel isolation has been experimentally demonstrated in both considered wavelength bands \cite{Patel2014,Wang2017,Peters2009}. In the section \ref{subsec:max_power_distance} different values of the crosstalk coefficient were also considered to assess its influence on the maximum allowable classical signal power and the quantum transmission distance.

Five classical launch powers were selected to analyze the influence of classical signal power on the secret-key yield: $P_{\mathrm{in}}=0.1,\ 0.5,\ 1,\ 5,$ and $10$ mW. These values cover a wide range of classical transmission conditions, from low-power operation to high-power optical transmission \cite{Cisco10GBASEER,CiscoOC192LR1550,FS10GZRC55}.

The influence of classical signal power, photon spectral width, optical filter bandwidth, and detection window duration on the secret-key yield was analyzed. Spectral and temporal parameters were optimized to determine configurations maximizing the secret-key yield for different fiber lengths and classical launch powers.

Furthermore, the maximum allowable classical signal power $P_{\max}(L)$ was determined as a function of fiber length, and the maximum quantum transmission distance $L_{\max}(P_{\mathrm{in}})$ was determined as a function of classical launch power.

The obtained results enable a comparison of the two transmission configurations, an assessment of the impact of Raman scattering and inter-channel crosstalk on QKD performance, and the determination of the limiting conditions for the coexistence of quantum and classical communication within a single optical fiber.

\subsection{Analysis with fixed parameters} \label{subsec:fixed_parameters}

In the first stage, a numerical analysis of the secret-key yield $K$, defined by Eq.~\eqref{eq:qkd_ideal_key_yield}, was performed using fixed spectral and temporal parameters. The reference value of the filter-width parameter $\sigma_f$ was adopted from \cite{lasota2025quantum}, while the photon spectral width $\sigma$ and the detection window duration $\tau$ were determined so as to maximize the average secret-key yield over the entire investigated range of transmission distances and classical launch powers for both quantum-channel configurations. The adopted parameter values, summarized in Table~\ref{tab:fixed_parameters}, remained unchanged across all investigated operating conditions, serving as a reference configuration for the subsequent optimization procedures. The remaining model parameters were kept consistent with the assumptions presented at the beginning of this section.

\begin{figure}[htbp]
    \centering
   \includegraphics[width=\linewidth]{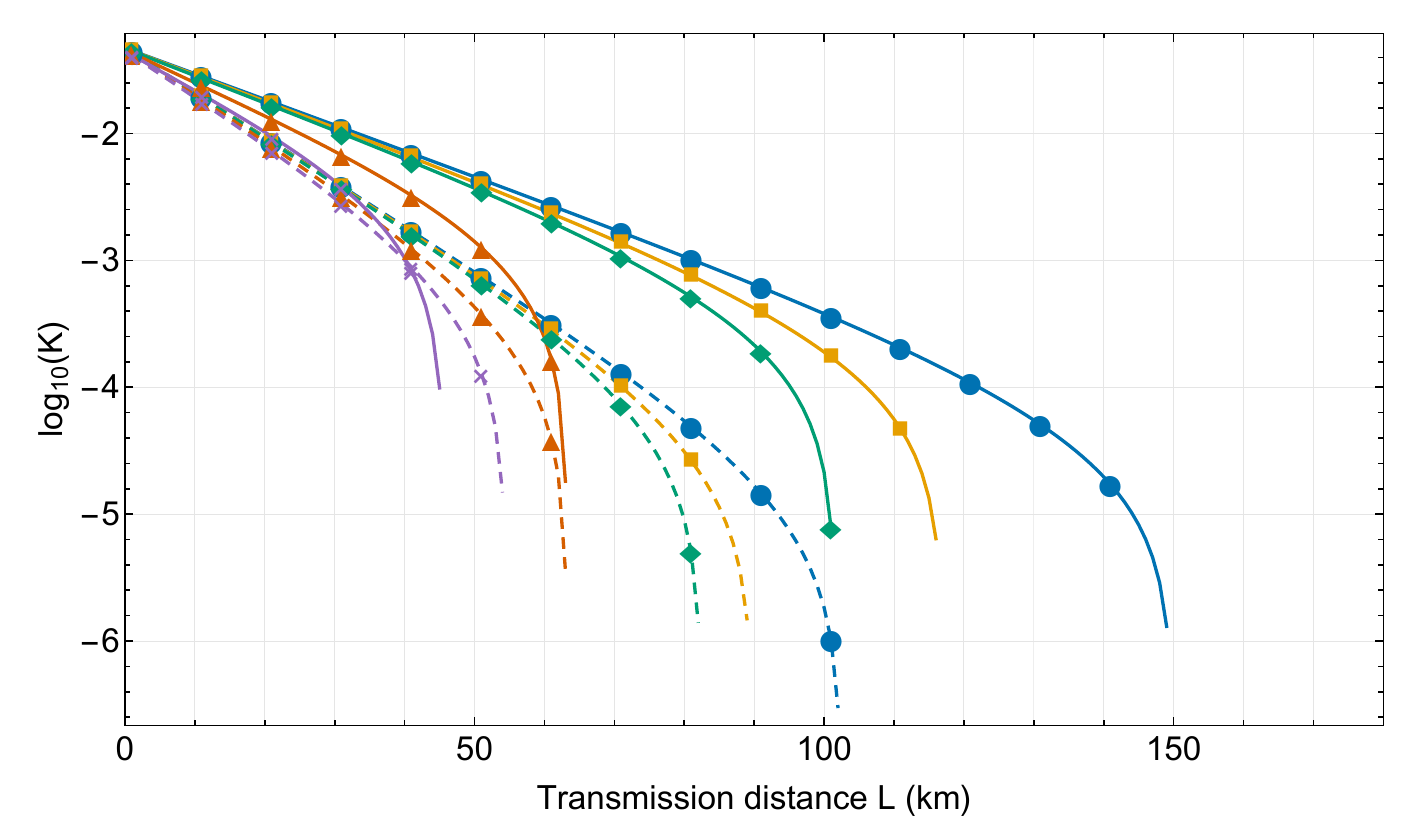}
      \caption{Secret-key yield $\log_{10}(K)$ as a function of fiber length $L$ for quantum-channel wavelengths of 1548 nm (solid lines) and 1310 nm (dashed lines). Colors and markers indicate the classical launch powers: 0.1~mW (blue, circle), 0.5~mW (orange, square), 1~mW (bluish green, diamond), 5~mW (vermilion, triangle), and 10~mW (purple, cross). All spectral and temporal parameters are kept fixed.}

    \label{fig:fixed_parameters}
\end{figure}

Figure~\ref{fig:fixed_parameters} presents the dependence of the logarithmic secret-key yield $\log_{10}(K)$ on fiber length for both quantum-channel configurations and the five considered classical launch powers. In both configurations, the secret-key yield decreases with increasing fiber length and classical launch power. At classical launch powers of 0.1, 0.5, and 1 mW, the 1548 nm quantum channel provides a longer transmission distance than the 1310 nm channel. The largest difference is observed at 0.1 mW, for which the maximum transmission distances are approximately 149 and 102 km, respectively. As the classical launch power increases, the difference in maximum transmission distance between the two configurations decreases, with comparable transmission distances at 5 mW. At 10 mW, the 1310 nm quantum channel provides a longer transmission distance owing to the negligible contribution of Raman noise in this wavelength band within the adopted model. Both configurations exhibit a sharp decrease in the secret-key yield near their maximum transmission distances.

\begin{table}[t]
\centering
\caption{Fixed parameters used in the numerical analysis.}
\label{tab:fixed_parameters}
\small
\setlength{\tabcolsep}{4pt}
\begin{tabular}{lcc}
\hline
Parameter & Symbol & Value \\
\hline
Photon bandwidth
& $\sigma/(2\pi)$
& $15.1$ GHz \\

Filter bandwidth
& $\sigma_f/(2\pi)$
& $50$ GHz \\

Detection window
& $\tau$
& $38.8$ ps \\
\hline
\end{tabular}
\end{table}

\subsection{One-dimensional optimization}
\label{subsec:optimization_1d}

In the next stage, a one-dimensional optimization of the secret-key yield $K$ was performed with respect to the photon spectral width $\sigma$. Unlike the analysis with fixed parameters, the photon spectral width was optimized independently for each fiber length and classical launch power. The filter-width parameter $\sigma_f$ remained fixed, while the detection window duration $\tau$ was determined by imposing a constant temporal detection probability of $p_d=0.99$. Using Eq.~\eqref{eq:qkd_temporal_probability}, the detection window duration was calculated as

\begin{equation}
\tau(\sigma)=
\frac{2\sqrt{\sigma^2+\sigma_f^2}}{\sigma\sigma_f}
\operatorname{erf}^{-1}(0.99).
\label{eq:optimization_1d_tau}
\end{equation}

Thus, the photon spectral width $\sigma$ was the only independent optimization parameter, and the optimized secret-key yield was defined as

\begin{equation}
K_{\mathrm{opt}}^{\mathrm{1D}}(L,P_{\mathrm{in}})
=
 \max_{\sigma\in[\sigma_{\min},\sigma_{\max}]}
K(L,P_{\mathrm{in}},\sigma,\sigma_f,\tau(\sigma)),
\label{eq:optimization_1d_key}
\end{equation}
where the domain of $\sigma$ is specified in Table~\ref{tab:optimization_1d_parameters}.

The optimization was performed for both quantum-channel configurations and the five classical launch powers considered in the previous subsection. The main parameters used in the numerical analysis are summarized in Table~\ref{tab:optimization_1d_parameters}. The remaining model parameters were kept consistent with the assumptions presented at the beginning of this section.

\begin{table}[t]
\centering
\caption{Parameters used in the one-dimensional optimization.}
\label{tab:optimization_1d_parameters}
\small
\setlength{\tabcolsep}{4pt}
\begin{tabular}{lcc}
\hline
Parameter & Symbol & Value \\
\hline
Photon bandwidth
& $\sigma/(2\pi)$
& $0.159$--$1264$ GHz \\
Filter bandwidth
& $\sigma_f/(2\pi)$
& $50$ GHz \\

Detection probability
& $p_d$
& $0.99$ \\

\hline
\end{tabular}
\end{table}

\begin{figure}[htbp]
    \centering
    \includegraphics[width=\linewidth]{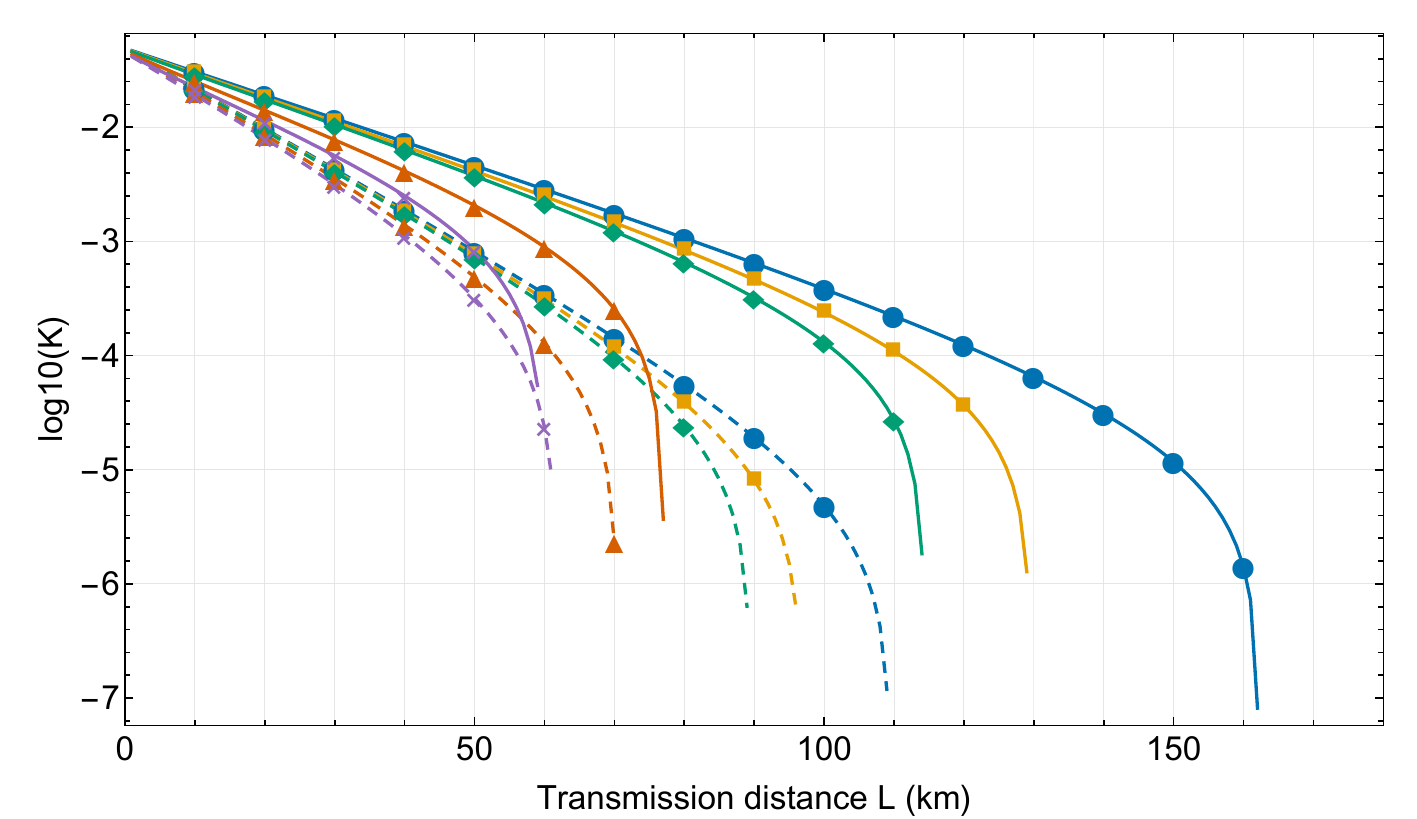}
    \caption{Optimized secret-key yield $\log_{10}(K)$ as a function of fiber length $L$ following one-dimensional optimization with $p_d=0.99$. Solid and dashed lines correspond to quantum-channel wavelengths of 1548 nm and 1310 nm, respectively. Colors and markers indicate the classical launch powers: 0.1~mW (blue, circle), 0.5~mW (orange, square), 1~mW (bluish green, diamond), 5~mW (vermilion, triangle), and 10~mW (purple, cross).}
    \label{fig:optimization_1d_key}
\end{figure}

\begin{figure}[htbp]
    \centering
    \includegraphics[width=\linewidth]{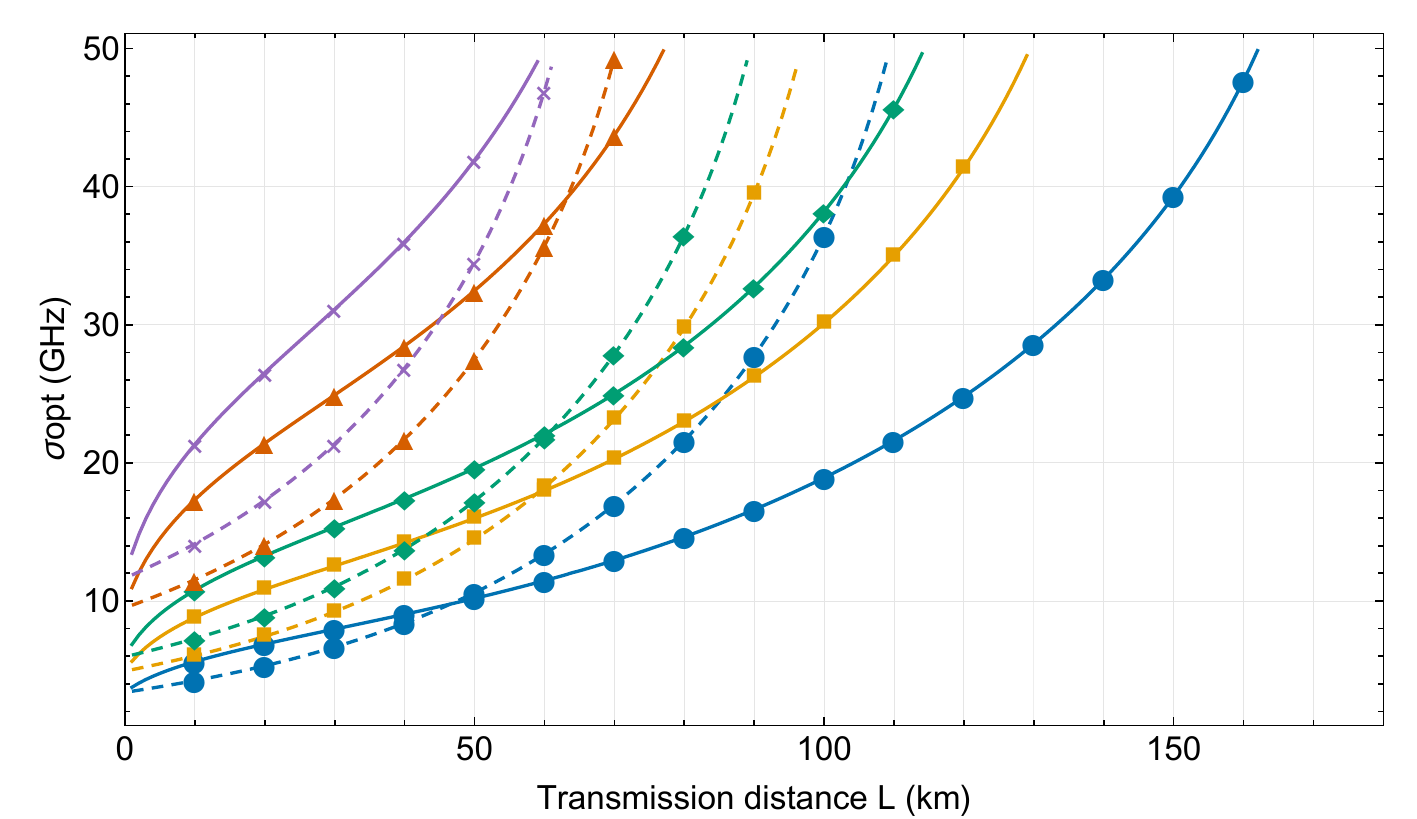}
    \caption{Optimal photon spectral width $\sigma_{\mathrm{opt}}$ as a function of fiber length $L$ following one-dimensional optimization. Solid and dashed lines correspond to quantum-channel wavelengths of 1548 nm and 1310 nm, respectively. Colors and markers indicate the classical launch powers: 0.1~mW (blue, circle), 0.5~mW (orange, square), 1~mW (bluish green, diamond), 5~mW (vermilion, triangle), and 10~mW (purple, cross).}
    \label{fig:optimization_1d_sigma}
\end{figure}

\begin{figure}[htbp]
    \centering
    \includegraphics[width=\linewidth]{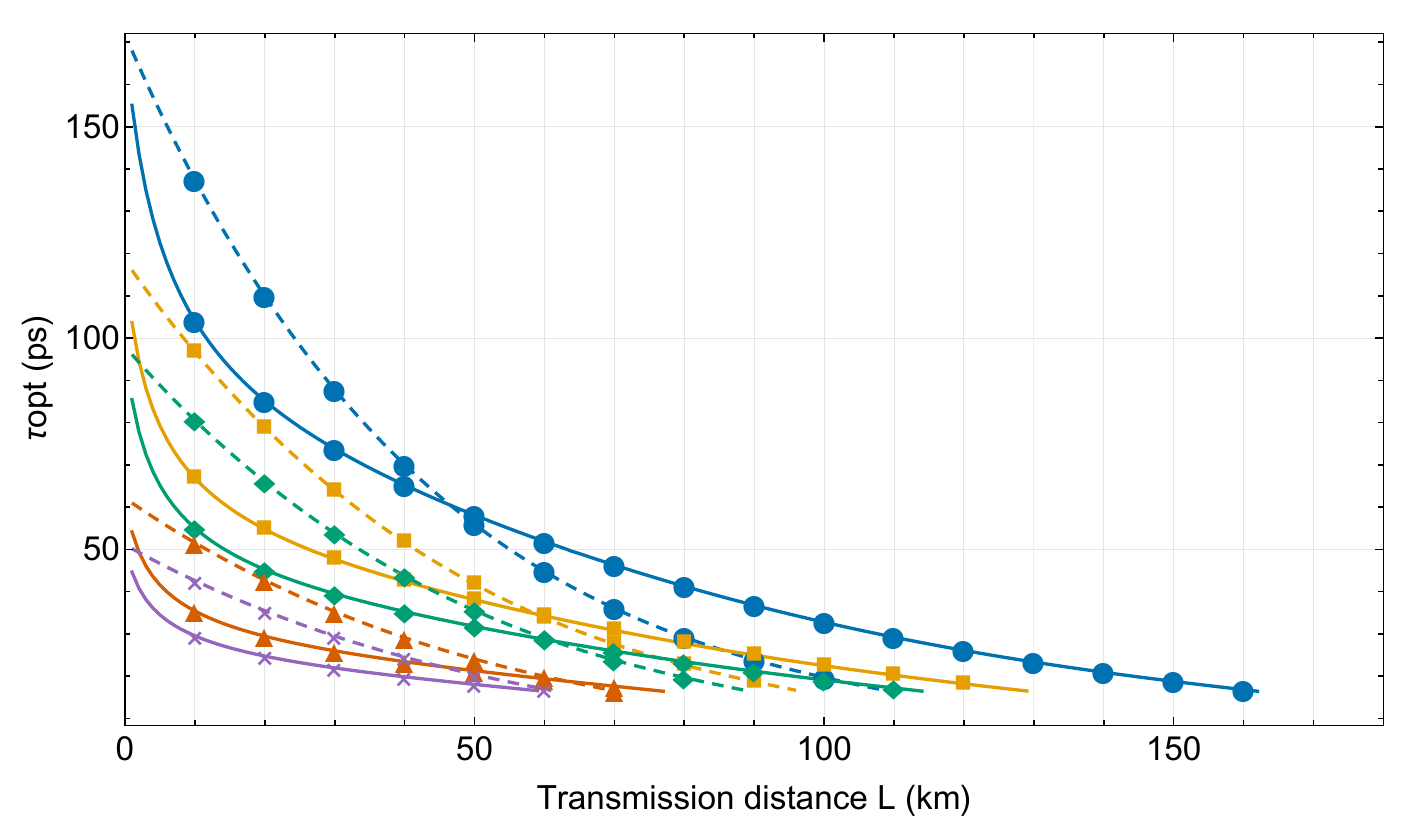}
    \caption{Detection window duration $\tau$ as a function of fiber length $L$ following one-dimensional optimization under the condition $p_d=0.99$. Solid and dashed lines correspond to quantum-channel wavelengths of 1548 nm and 1310 nm, respectively. Colors and markers indicate the classical launch powers: 0.1~mW (blue, circle), 0.5~mW (orange, square), 1~mW (bluish green, diamond), 5~mW (vermilion, triangle), and 10~mW (purple, cross).}
    \label{fig:optimization_1d_tau}
\end{figure}

Figures~\ref{fig:optimization_1d_key}--\ref{fig:optimization_1d_tau} present the dependence of the optimized secret-key yield $\log_{10}(K)$, the optimal photon spectral width $\sigma_{\mathrm{opt}}$, and the corresponding detection window duration $\tau$ on fiber length, respectively. The results are shown for quantum-channel wavelengths of 1548 nm and 1310 nm and the five considered classical launch powers.

The results of the one-dimensional optimization presented in Fig.~\ref{fig:optimization_1d_key} indicate that the secret-key yield decreases with increasing fiber length and classical launch power. For classical launch powers ranging from 0.1 to 5 mW, the 1548 nm quantum channel provides a longer transmission distance, whereas at 10 mW, the 1310 nm channel is slightly more advantageous. In both quantum-channel configurations, the optimal photon spectral width increases with increasing transmission distance and classical launch power, as shown in Fig.~\ref{fig:optimization_1d_sigma}, while the detection window duration decreases, as shown in Fig.~\ref{fig:optimization_1d_tau}. This allows for more effective suppression of detected noise while maintaining a 99\% probability of detecting the signal photon within the detection window.

\subsection{Two-dimensional optimization}
\label{subsec:optimization_2d}

In the next stage, a two-dimensional optimization of the secret-key yield $K$ was performed with respect to the photon spectral width $\sigma$ and the detection window duration $\tau$. Unlike the one-dimensional optimization, the condition $p_d=0.99$ was removed, allowing both parameters to be optimized independently for each fiber length and classical launch power. The filter-width parameter $\sigma_f$ remained fixed. The optimized secret-key yield was defined as

\begin{equation}
K_{\mathrm{opt}}^{\mathrm{2D}}(L,P_{\mathrm{in}})
=
\max_{(\sigma,\tau)\in\mathcal{D}}
K(L,P_{\mathrm{in}},\sigma,\sigma_f,\tau),
\label{eq:optimization_2d_key}
\end{equation}
where $\mathcal{D}$ denotes the domain for the variables $\sigma$ and $\tau$ with the boundaries specified in Table~\ref{tab:optimization_2d_parameters}.

The optimization was performed for both quantum-channel configurations and the five classical launch powers considered in the previous subsections. The main parameters used in the numerical analysis are summarized in Table~\ref{tab:optimization_2d_parameters}. The remaining model parameters were kept consistent with the assumptions presented at the beginning of this section.

\begin{table}[t]
\centering
\caption{Parameters used in the two-dimensional optimization.}
\label{tab:optimization_2d_parameters}
\small
\setlength{\tabcolsep}{4pt}
\begin{tabular}{lcc}
\hline
Parameter & Symbol & Value \\
\hline
Photon bandwidth
& $\sigma/(2\pi)$
& $0.159$--$1264$ GHz \\

Detection window
& $\tau$
& $1$--$1000$ ps \\

Filter bandwidth
& $\sigma_f/(2\pi)$
& $50$ GHz \\

\hline
\end{tabular}
\end{table}

\begin{figure}[htbp]
    \centering
    \includegraphics[width=\linewidth]{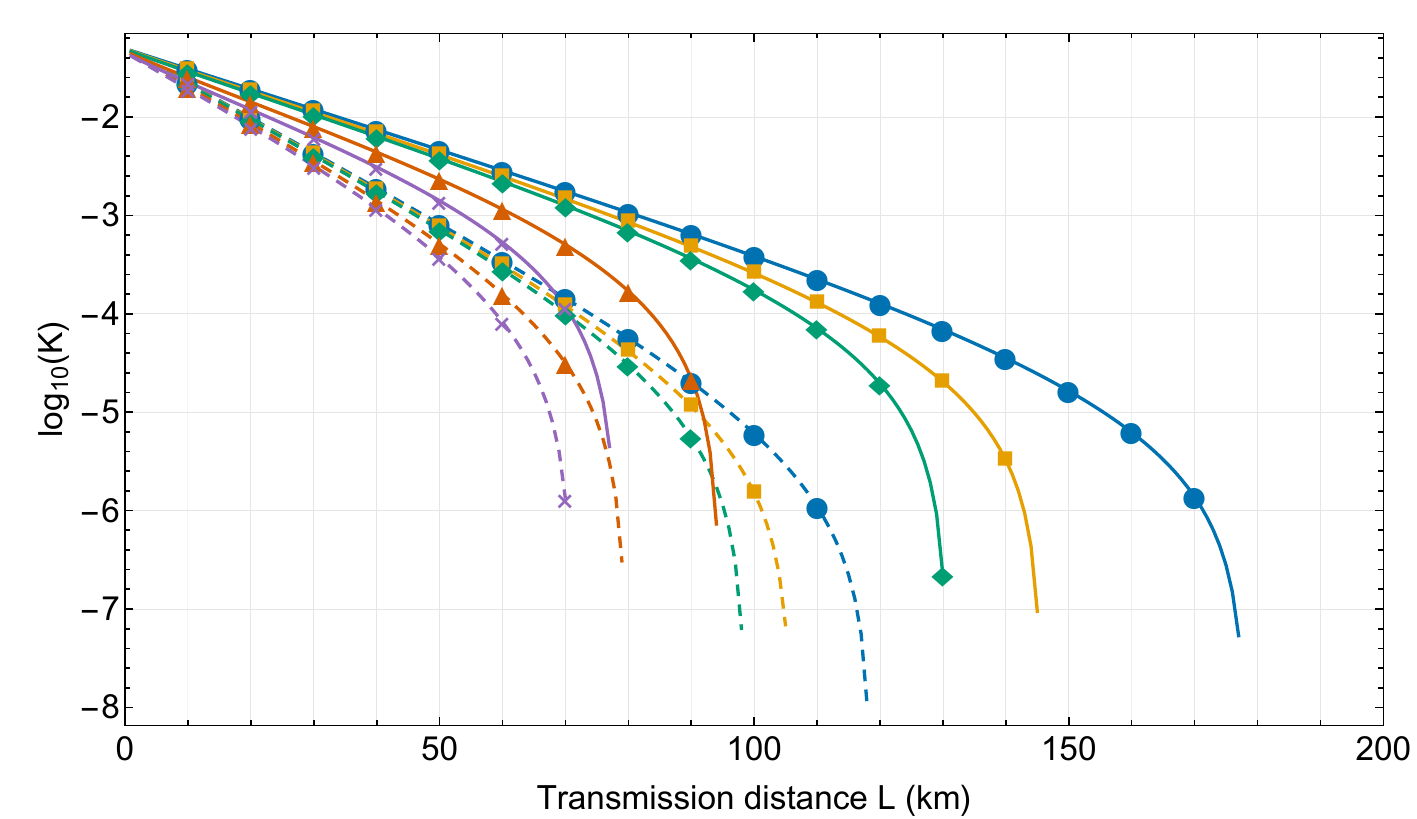}
    \caption{Optimized secret-key yield $\log_{10}(K)$ as a function of fiber length $L$ following two-dimensional optimization. Solid and dashed lines correspond to quantum-channel wavelengths of 1548 nm and 1310 nm, respectively. Colors and markers indicate the classical launch powers: 0.1~mW (blue, circle), 0.5~mW (orange, square), 1~mW (bluish green, diamond), 5~mW (vermilion, triangle), and 10~mW (purple, cross).}
    \label{fig:optimization_2d_key}
\end{figure}

\begin{figure}[htbp]
    \centering
    \includegraphics[width=\linewidth]{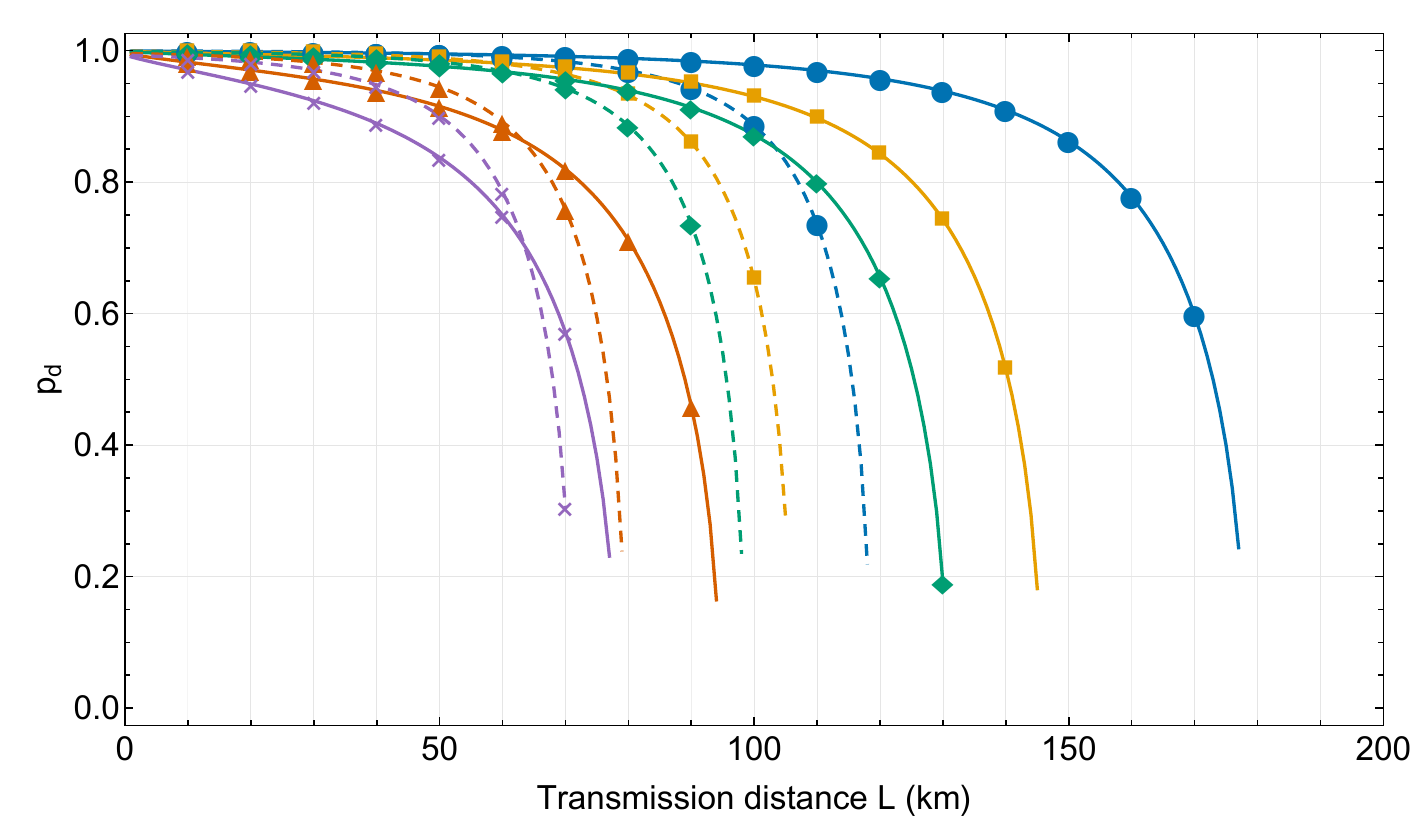}
    \caption{Temporal detection probability $p_d$ as a function of fiber length $L$ following two-dimensional optimization. Solid and dashed lines correspond to quantum-channel wavelengths of 1548 nm and 1310 nm, respectively. Colors and markers indicate the classical launch powers: 0.1~mW (blue, circle), 0.5~mW (orange, square), 1~mW (bluish green, diamond), 5~mW (vermilion, triangle), and 10~mW (purple, cross).}
    \label{fig:optimization_2d_pd}
\end{figure}

\begin{figure}[htbp]
    \centering
    \includegraphics[width=\linewidth]{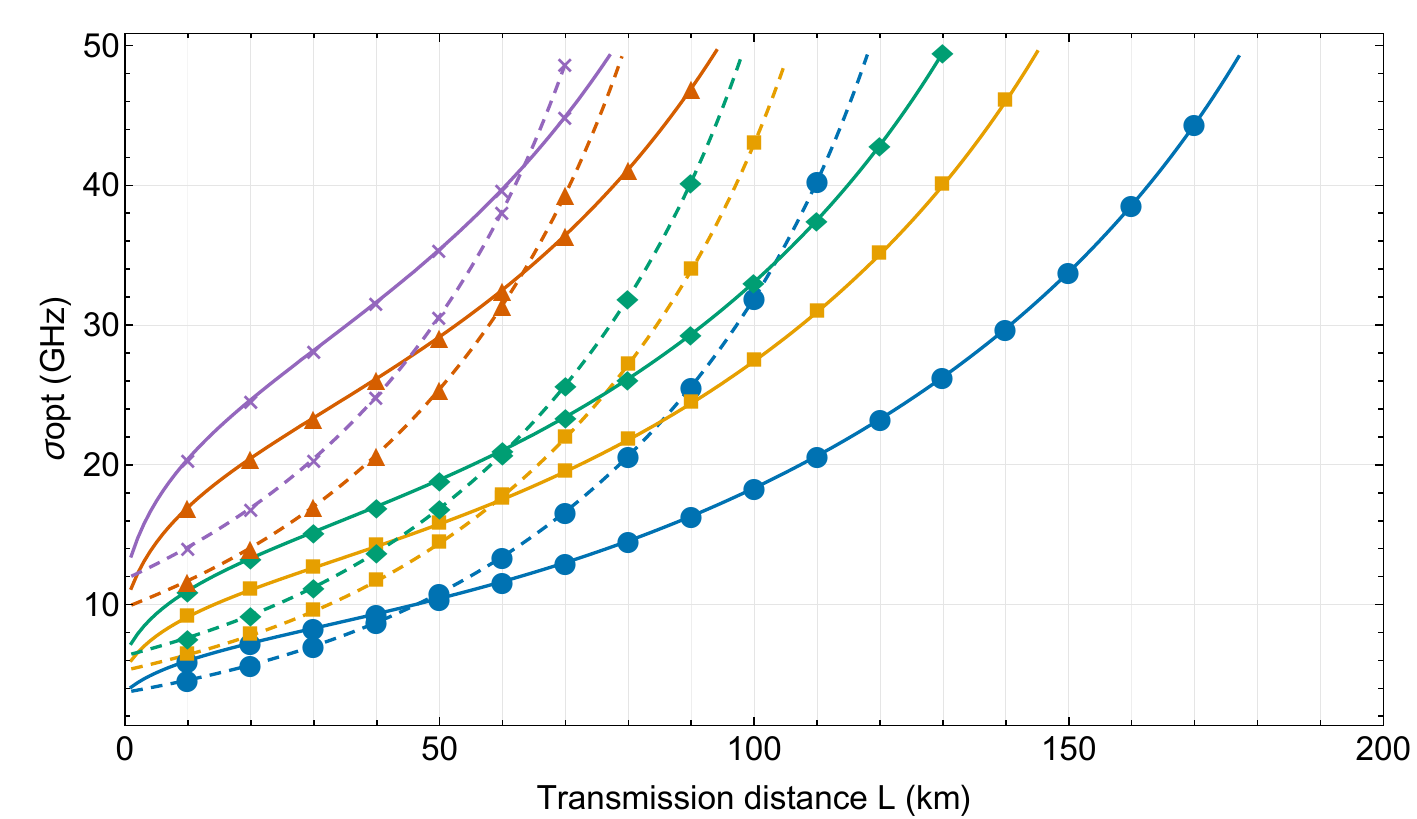}
    \caption{Optimal photon spectral width $\sigma_{\mathrm{opt}}$ as a function of fiber length $L$ following two-dimensional optimization. Solid and dashed lines correspond to quantum-channel wavelengths of 1548 nm and 1310 nm, respectively. Colors and markers indicate the classical launch powers: 0.1~mW (blue, circle), 0.5~mW (orange, square), 1~mW (bluish green, diamond), 5~mW (vermilion, triangle), and 10~mW (purple, cross).}
    \label{fig:optimization_2d_sigma}
\end{figure}

\begin{figure}[htbp]
    \centering
    \includegraphics[width=\linewidth]{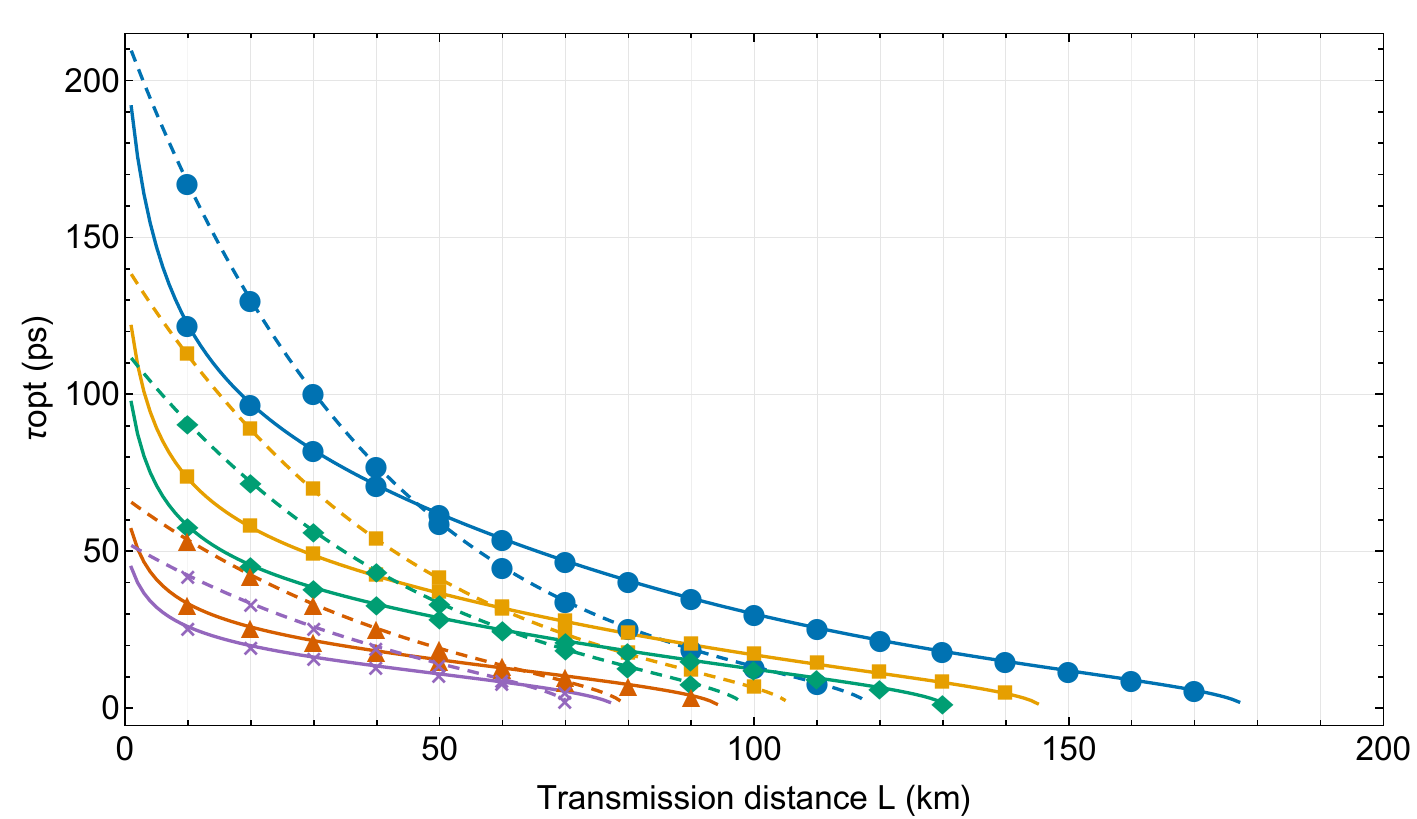}
    \caption{Optimal detection window duration $\tau_{\mathrm{opt}}$ as a function of fiber length $L$ following two-dimensional optimization. Solid and dashed lines correspond to quantum-channel wavelengths of 1548 nm and 1310 nm, respectively. Colors and markers indicate the classical launch powers: 0.1~mW (blue, circle), 0.5~mW (orange, square), 1~mW (bluish green, diamond), 5~mW (vermilion, triangle), and 10~mW (purple, cross).}
    \label{fig:optimization_2d_tau}
\end{figure}

Figures~\ref{fig:optimization_2d_key}--\ref{fig:optimization_2d_tau} present the dependence of the optimized secret-key yield $\log_{10}(K)$, the temporal detection probability $p_d$, the optimal photon spectral width $\sigma_{\mathrm{opt}}$, and the optimal detection window duration $\tau_{\mathrm{opt}}$ on fiber length, respectively. The results are shown for quantum-channel wavelengths of 1548 nm and 1310 nm and the five considered classical launch powers.

The results of the two-dimensional optimization presented in Fig.~\ref{fig:optimization_2d_key} indicate an increase in both the secret-key yield and the maximum transmission distance compared with the one-dimensional optimization. For all considered classical launch powers, the 1548 nm quantum channel provides a longer transmission distance. In both quantum-channel configurations, the optimal photon spectral width increases with increasing fiber length and classical launch power, as shown in Fig.~\ref{fig:optimization_2d_sigma}, while the detection window duration and the probability of detecting the photon within this window decrease, as shown in Figs.~\ref{fig:optimization_2d_tau} and~\ref{fig:optimization_2d_pd}, respectively. In contrast to the one-dimensional optimization, independent optimization of the detection window duration enables more effective suppression of detected noise at the expense of a reduced probability of detecting the signal photon.

\subsection{Influence of optical filter bandwidth}
\label{subsec:filter_bandwidth}

In the next stage, the influence of the optical filter bandwidth on the maximum QKD transmission distance was investigated. For this purpose, nine fixed values of the filter-width parameter were considered, expressed in ordinary-frequency units as follows:
\begin{equation}
\frac{\sigma_f}{2\pi}
\in
\{20,30,50,100,200,500,800,1000,1200\}
\ \mathrm{GHz}.
\label{eq:filter_bandwidth_values}
\end{equation}

For each filter bandwidth, an independent two-dimensional optimization of the secret-key yield $K$ was performed with respect to the photon spectral width $\sigma$ and the detection window duration $\tau$, according to Eq.~\eqref{eq:optimization_2d_key}. The filter bandwidth remained fixed during each optimization, while the other two parameters were independently adjusted for each fiber length and classical launch power.

The calculations were performed for both quantum-channel configurations and the five classical launch powers considered in the previous subsections. All remaining model parameters were kept unchanged.

For each fixed filter-width parameter and classical launch power, the maximum QKD transmission distance was determined from the boundary beyond which no positive optimized secret-key yield could be obtained. Specifically, defining the optimal value of the key $K_{\mathrm{opt}}^{\mathrm{2D}}(L,P_{\mathrm{in}})$ as in Eq.~\eqref{eq:optimization_2d_key} and the remaining
parameters are held fixed, we define
\begin{equation}
    L_{\max}=\sup\left\{L\geq 0:
    K_{\mathrm{opt}}^{\mathrm{2D}}(L,P_{\mathrm{in}})>0\right\}.
    \label{eq:qkd_maximum_distance}
\end{equation}
For a continuous optimized yield with a single transition from positive to zero values, $L_{\max}$ is the cutoff distance satisfying $K_{\mathrm{opt}}^{\mathrm{2D}}(L_{\max},P_{\mathrm{in}})=0$. Tables~\ref{tab:qkd-lmax-1548} and~\ref{tab:qkd-lmax-1310} report the resulting maximum transmission distances for quantum-channel wavelengths of 1548~nm and 1310~nm, respectively.

\begin{table}[t]
\centering
\caption{Maximum QKD transmission distance $L_{\max}$ (km) at $\lambda_q=1548$~nm for different optical filter bandwidths and classical launch powers.}
\label{tab:qkd-lmax-1548}
\small
\setlength{\tabcolsep}{5pt}
\begin{tabular}{rccccc}
\hline
$\sigma_f/(2\pi)$ (GHz) & \multicolumn{5}{c}{$P_{\mathrm{in}}$ (mW)} \\
\cline{2-6}
 & 0.1 & 0.5 & 1 & 5 & 10 \\
\hline
20   & 170 & 140 & 126 & 90 & 74 \\
30   & 174 & 143 & 128 & 92 & 76 \\
50   & 177 & 145 & 130 & 94 & 77 \\
100  & 180 & 147 & 131 & 95 & 79 \\
200  & 181 & 147 & 131 & 95 & 78 \\
500  & 177 & 142 & 126 & 90 & 73 \\
800  & 171 & 136 & 121 & 83 & 66 \\
1000 & 168 & 133 & 117 & 80 & 62 \\
1200 & 165 & 129 & 114 & 76 & 59 \\
\hline
\end{tabular}
\end{table}

\begin{table}[t]
\centering
\caption{Maximum QKD transmission distance $L_{\max}$ (km) at $\lambda_q=1310$~nm for different optical filter bandwidths and classical launch powers.}
\label{tab:qkd-lmax-1310}
\small
\setlength{\tabcolsep}{5pt}
\begin{tabular}{rccccc}
\hline
$\sigma_f/(2\pi)$ (GHz) & \multicolumn{5}{c}{$P_{\mathrm{in}}$ (mW)} \\
\cline{2-6}
 & 0.1 & 0.5 & 1 & 5 & 10 \\
\hline
20   & 107 & 94  & 87  & 67  & 59 \\
30   & 112 & 99  & 92  & 73  & 64 \\
50   & 118 & 105 & 98  & 79  & 70 \\
100  & 126 & 114 & 106 & 88  & 79 \\
200  & 134 & 122 & 115 & 96  & 87 \\
500  & 143 & 130 & 123 & 104 & 96 \\
800  & 145 & 133 & 125 & 107 & 98 \\
1000 & 146 & 134 & 126 & 107 & 99 \\
1200 & 147 & 134 & 127 & 108 & 99 \\
\hline
\end{tabular}
\end{table}

The results indicate that the influence of the optical filter bandwidth on the maximum transmission distance and secret-key yield depends on the quantum-channel wavelength. For the 1548 nm channel, the longest transmission distances were obtained for filter bandwidths of 100--200 GHz, while further increasing the bandwidth reduced the achievable transmission distance without significantly improving the secret-key yield at shorter distances. In contrast, for the 1310 nm channel, increasing the filter bandwidth improved both the maximum transmission distance and the secret-key yield, with only marginal improvements above 800 GHz. For both quantum-channel configurations, increasing the classical launch power reduced the maximum QKD transmission distance.

\subsection{Three-dimensional optimization}
\label{subsec:optimization_3d}

In the next stage, a three-dimensional optimization of the secret-key yield $K$ was performed with respect to the photon spectral width $\sigma$, the filter-width parameter $\sigma_f$, and the detection window duration $\tau$. Unlike the two-dimensional optimization, the filter bandwidth was no longer fixed, allowing all three parameters to be optimized independently for each fiber length and classical launch power. The optimized secret-key yield was defined as

\begin{equation}
K_{\mathrm{opt}}^{\mathrm{3D}}(L,P_{\mathrm{in}})
=
\max_{(\sigma,\sigma_f,\tau)\in \mathcal{D'}}
K(L,P_{\mathrm{in}},\sigma,\sigma_f,\tau),
\label{eq:optimization_3d_key}
\end{equation}
where $\mathcal{D'}$ denotes the domain used in the numerical analysis as specified in Table~\ref{tab:optimization_3d_parameters}.

The optimization was performed for both quantum-channel configurations and the five classical launch powers considered in the previous subsections. The remaining model parameters were kept consistent with the assumptions presented at the beginning of this section.

\begin{table}[t]
\centering
\caption{Parameters used in the three-dimensional optimization.}
\label{tab:optimization_3d_parameters}
\small
\setlength{\tabcolsep}{4pt}
\begin{tabular}{lcc}
\hline
Parameter & Symbol & Value \\
\hline
Photon bandwidth
& $\sigma/(2\pi)$
& $0.159$--$1264$ GHz \\

Filter bandwidth
& $\sigma_f/(2\pi)$
& $1$--$1200$ GHz \\

Detection window
& $\tau$
& $1$--$1000$ ps \\

\hline
\end{tabular}
\end{table}

\begin{figure}[htbp]
    \centering
    \includegraphics[width=\linewidth]{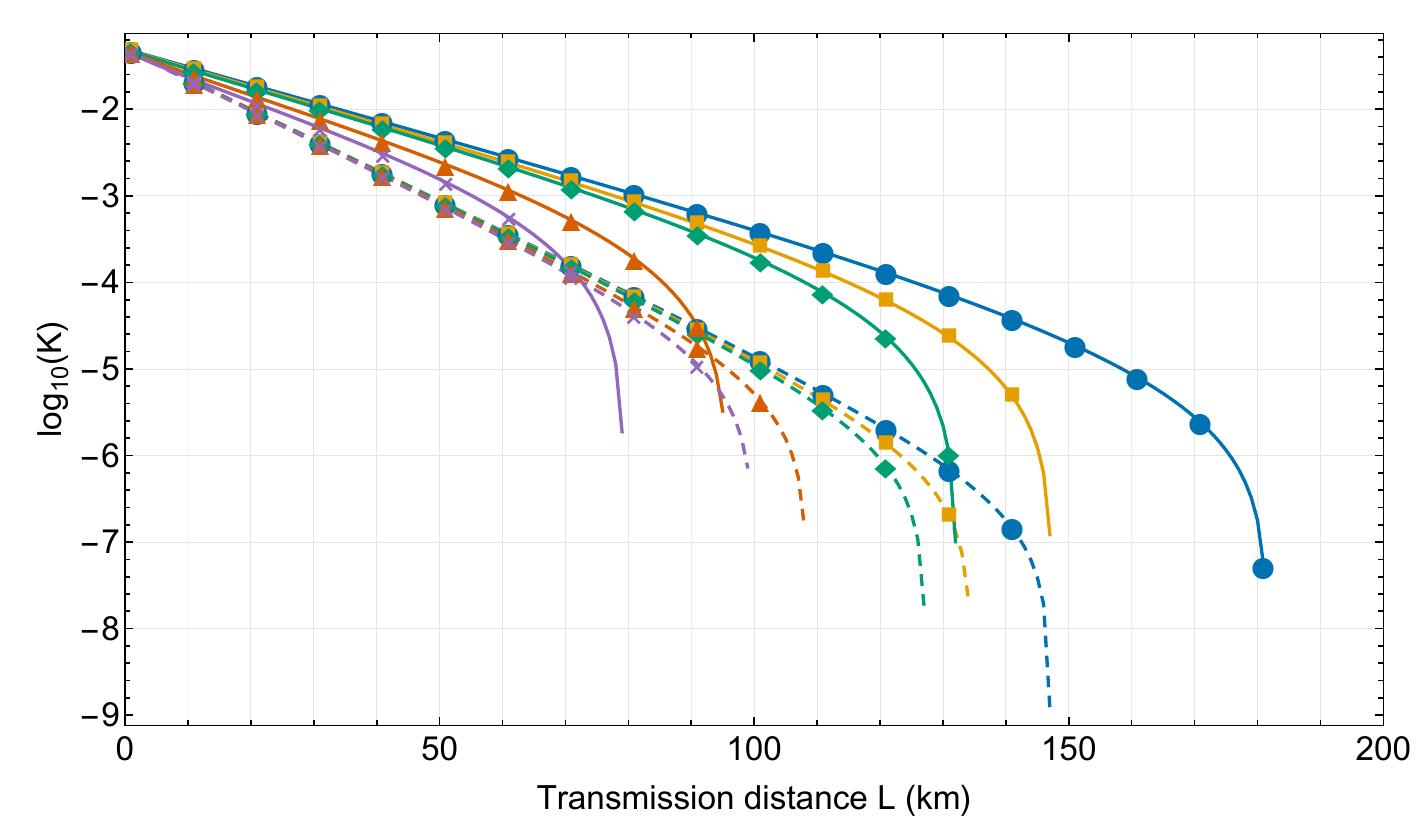}
    \caption{Optimized secret-key yield $\log_{10}(K)$ as a function of fiber length $L$ following three-dimensional optimization. Solid and dashed lines correspond to quantum-channel wavelengths of 1548 nm and 1310 nm, respectively. Colors and markers indicate the classical launch powers: 0.1~mW (blue, circle), 0.5~mW (orange, square), 1~mW (bluish green, diamond), 5~mW (vermilion, triangle), and 10~mW (purple, cross).}
    \label{fig:optimization_3d_key}
\end{figure}

\begin{figure}[htbp]
    \centering
     \includegraphics[width=\linewidth]{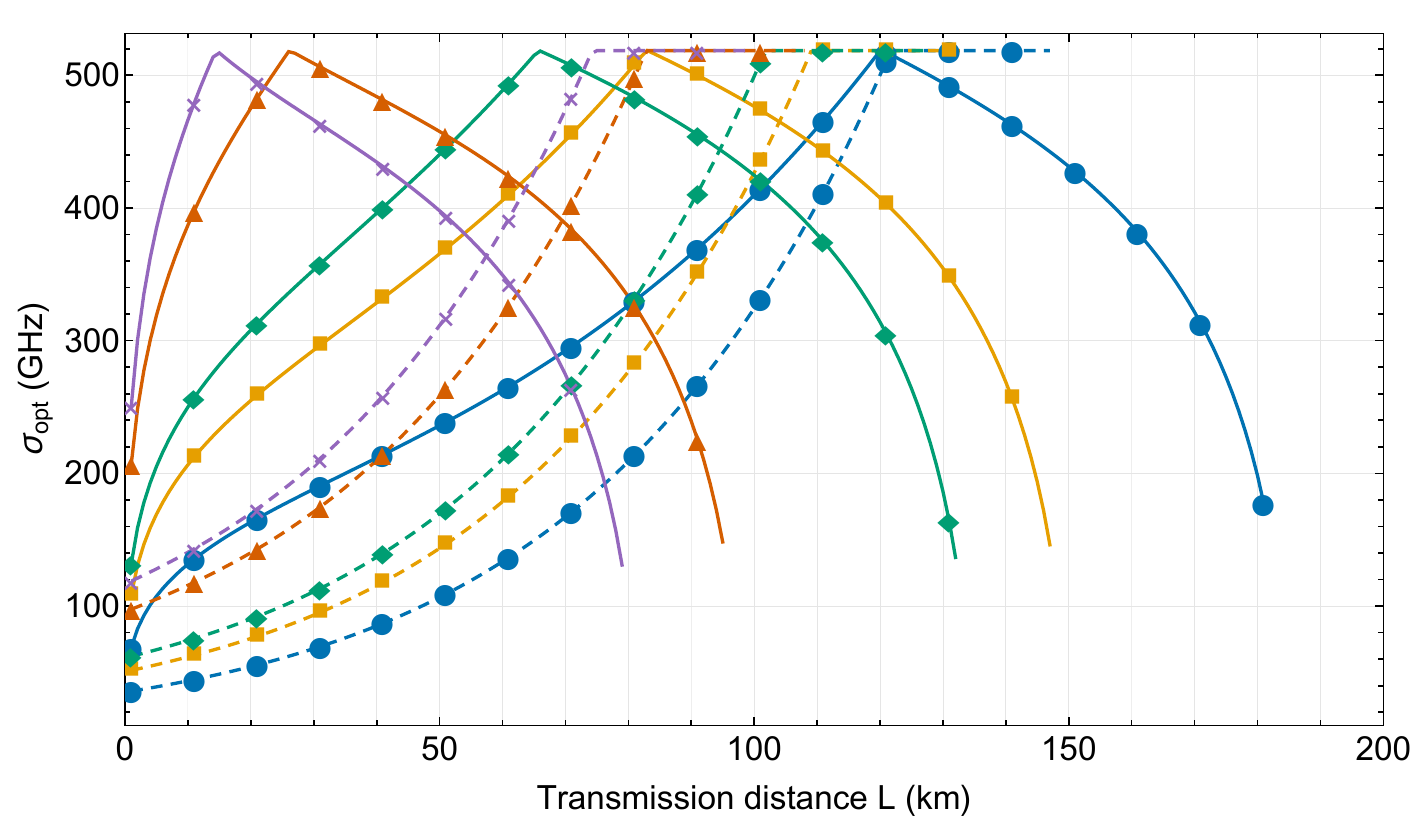}
    \caption{Optimal photon spectral width $\sigma_{\mathrm{opt}}$ as a function of fiber length $L$ following three-dimensional optimization. Solid and dashed lines correspond to quantum-channel wavelengths of 1548 nm and 1310 nm, respectively. Colors and markers indicate the classical launch powers: 0.1~mW (blue, circle), 0.5~mW (orange, square), 1~mW (bluish green, diamond), 5~mW (vermilion, triangle), and 10~mW (purple, cross).}
    \label{fig:optimization_3d_sigma}
\end{figure}

\begin{figure}[htbp]
    \centering
    \includegraphics[width=\linewidth]{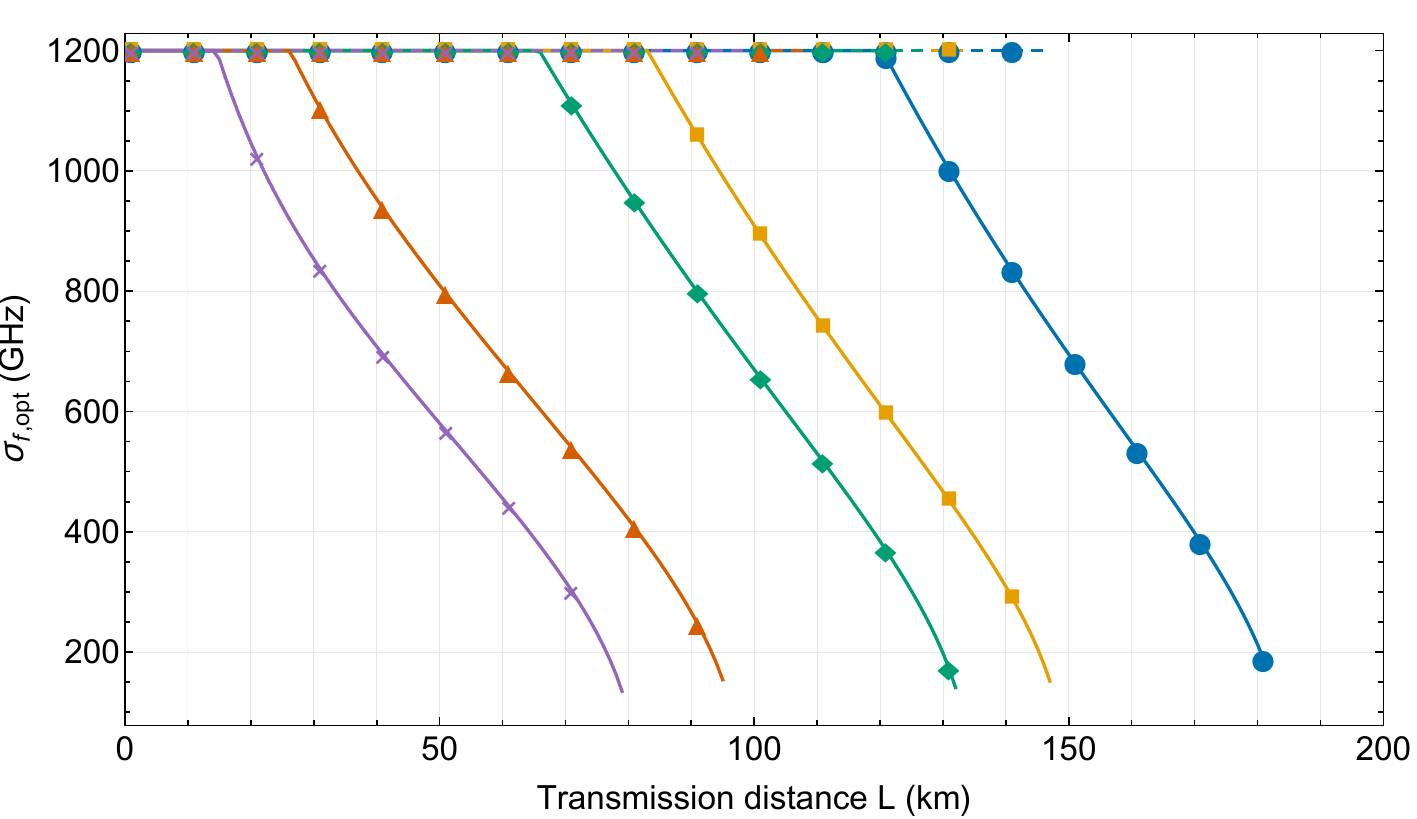}
    \caption{Optimal Gaussian filter bandwidth $\sigma_{f,\mathrm{opt}}$ as a function of fiber length $L$ following three-dimensional optimization. Solid and dashed lines correspond to quantum-channel wavelengths of 1548 nm and 1310 nm, respectively. Colors and markers indicate the classical launch powers: 0.1~mW (blue, circle), 0.5~mW (orange, square), 1~mW (bluish green, diamond), 5~mW (vermilion, triangle), and 10~mW (purple, cross).}
    \label{fig:optimization_3d_sigma_f}
\end{figure}

\begin{figure}[htbp]
    \centering
     \includegraphics[width=\linewidth]{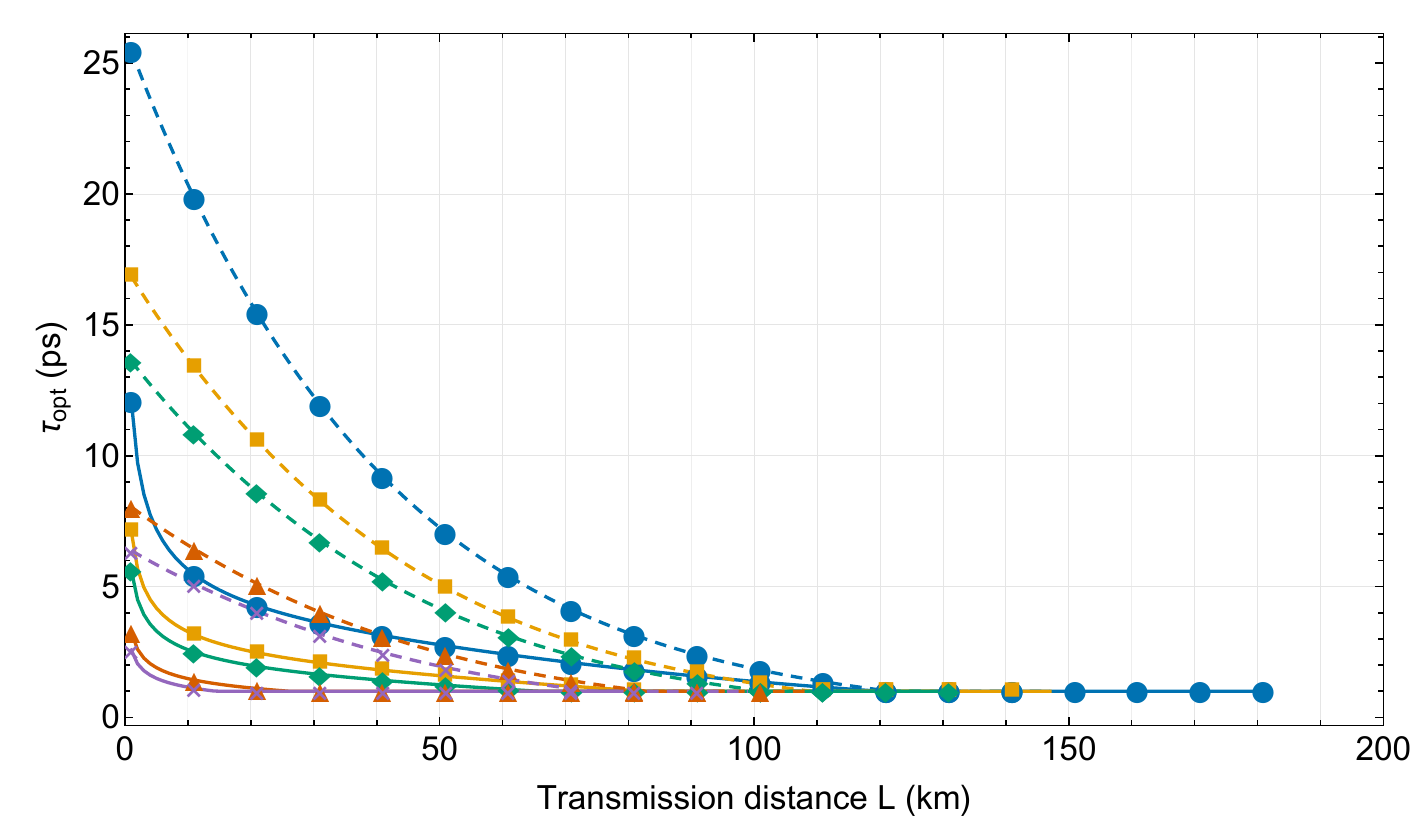}
    \caption{Optimal detection window duration $\tau_{\mathrm{opt}}$ as a function of fiber length $L$ following three-dimensional optimization. Solid and dashed lines correspond to quantum-channel wavelengths of 1548 nm and 1310 nm, respectively. Colors and markers indicate the classical launch powers: 0.1~mW (blue, circle), 0.5~mW (orange, square), 1~mW (bluish green, diamond), 5~mW (vermilion, triangle), and 10~mW (purple, cross).}
    \label{fig:optimization_3d_tau}
\end{figure}

\begin{figure}[htbp]
    \centering
    \includegraphics[width=\linewidth]{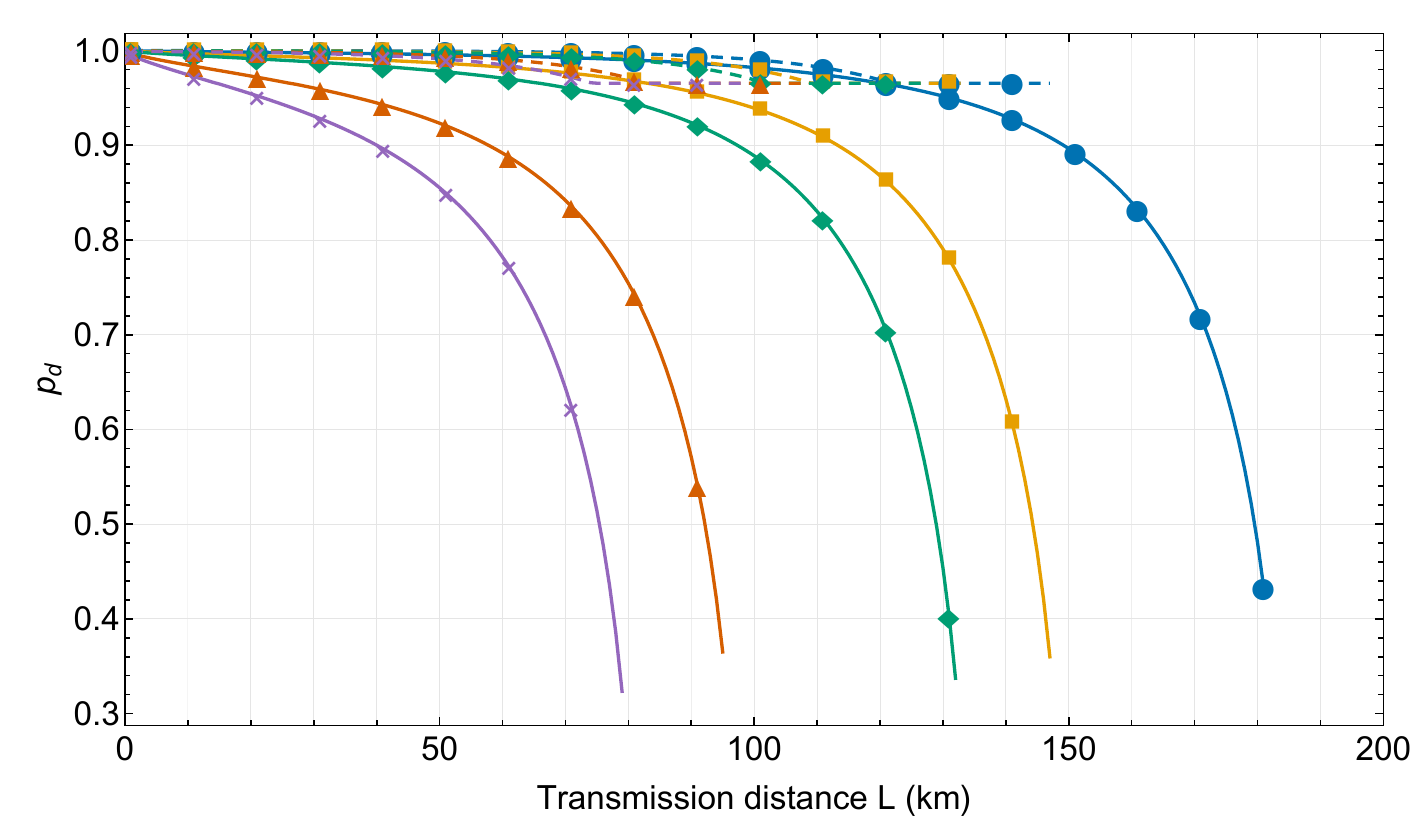}
    \caption{Temporal detection probability $p_d$ as a function of fiber length $L$, calculated using the parameters obtained from the three-dimensional optimization. Solid and dashed lines correspond to quantum-channel wavelengths of 1548 nm and 1310 nm, respectively. Colors and markers indicate the classical launch powers: 0.1~mW (blue, circle), 0.5~mW (orange, square), 1~mW (bluish green, diamond), 5~mW (vermilion, triangle), and 10~mW (purple, cross).}
    \label{fig:optimization_3d_pd}
\end{figure}

Figures~\ref{fig:optimization_3d_key}--\ref{fig:optimization_3d_pd} present the dependence of the optimized secret-key yield $\log_{10}(K)$, the optimal photon spectral width $\sigma_{\mathrm{opt}}$, the optimal Gaussian filter-width parameter $\sigma_{f,\mathrm{opt}}$, the optimal detection window duration $\tau_{\mathrm{opt}}$, and the corresponding temporal detection probability $p_d$ on fiber length, respectively. The results are shown for quantum-channel wavelengths of 1548 nm and 1310 nm and the five considered classical launch powers.

The results of the three-dimensional optimization presented in Fig.~\ref{fig:optimization_3d_key} indicate that the secret-key yield decreases with increasing fiber length and classical launch power. For the 1548 nm quantum channel, the optimal photon spectral width increases until the detection window duration reaches the lower bound of its optimization range, after which it decreases with increasing transmission distance. At the same time, the optimal filter bandwidth decreases. For the 1310 nm quantum channel, the filter bandwidth remains at the upper bound of the optimization range, while the optimal photon spectral width increases until it reaches a constant value, as shown in Figs.~\ref{fig:optimization_3d_sigma} and~\ref{fig:optimization_3d_sigma_f}. In both quantum-channel configurations, the detection window duration decreases until it reaches the imposed lower bound, as shown in Fig.~\ref{fig:optimization_3d_tau}. The probability $p_d$, presented in Fig.~\ref{fig:optimization_3d_pd}, remains close to unity for the 1310 nm quantum channel, whereas for the 1548 nm channel, it decreases with increasing transmission distance and classical launch power.

\subsection{Comparative analysis of optimization methods}
\label{subsec:comparative_analysis}

To quantitatively assess the effectiveness of the considered optimization methods, the results of the one-, two-, and three-dimensional optimizations were compared with those obtained using fixed parameters. The comparative analysis also included two-dimensional optimization with filter bandwidths selected based on the results presented in Section~\ref{subsec:filter_bandwidth}.

\begin{figure}[htbp]
    \centering
    \includegraphics[width=\linewidth]{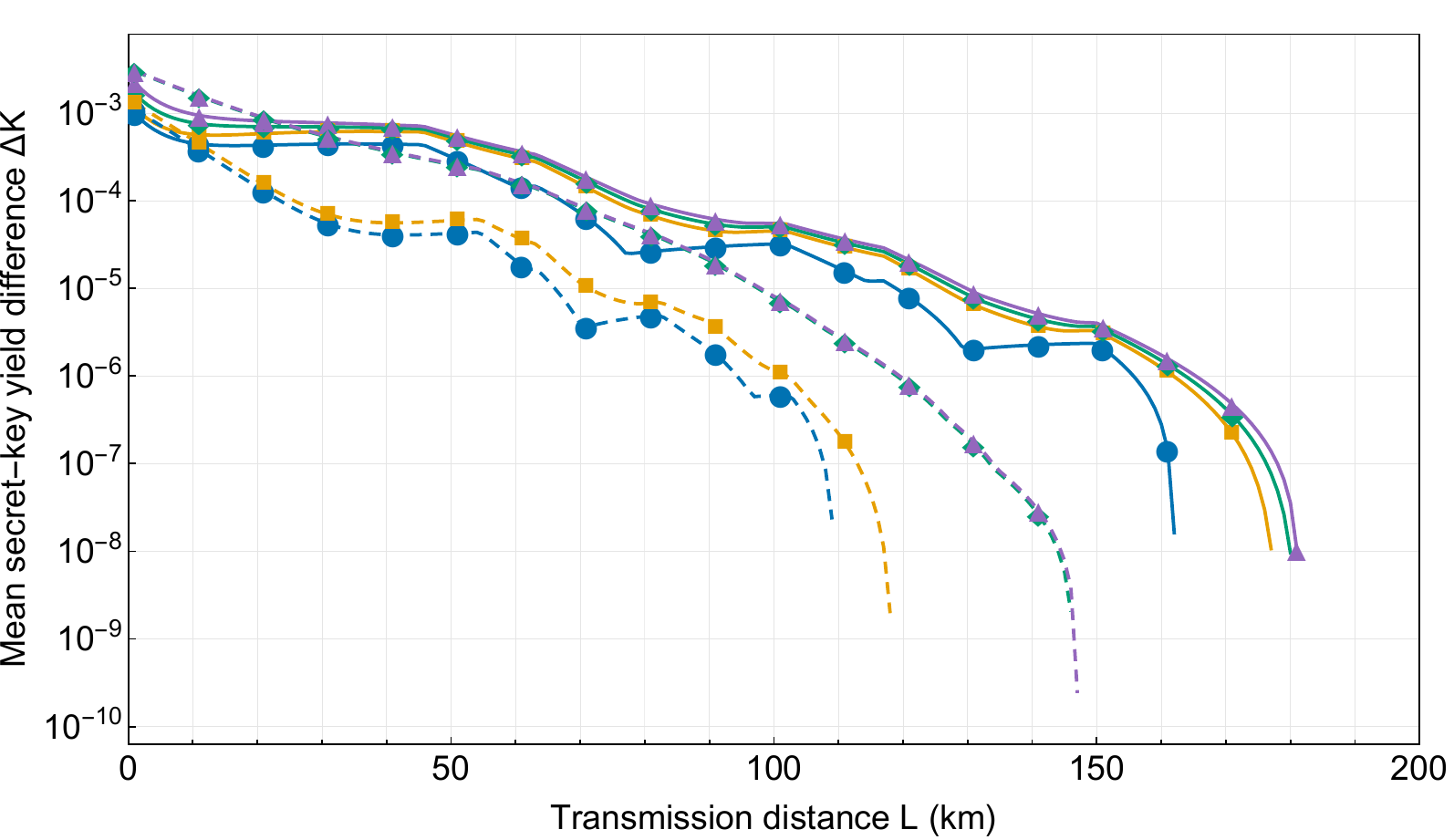}
    \caption{Mean difference in the secret-key yield between each optimization method and the fixed-parameter configuration as a function of fiber length, averaged over the five considered classical launch powers. Solid and dashed lines correspond to quantum-channel wavelengths of 1548~nm and 1310~nm, respectively. Colors and markers indicate the optimization methods: 1D (blue, circle), 2D (orange, square), 2D$^*$ (bluish green, diamond), and 3D (purple, triangle).}
    \label{fig:comparative_key}
\end{figure}

Table~\ref{tab:comparative_lmax} summarizes the maximum QKD transmission distances obtained for the individual optimization methods and the fixed-parameter configuration for both quantum-channel wavelengths and all considered classical launch powers. Figure~\ref{fig:comparative_key} presents the mean difference in the secret-key yield between each optimization method and the fixed-parameter configuration as a function of fiber length. For each transmission distance and quantum-channel wavelength, the difference was averaged over the five considered classical launch powers.

\begin{table}[t]
\centering
\caption{Comparison of maximum QKD transmission distances $L_{\max}$ (km) for different optimization methods and classical launch powers.}
\label{tab:comparative_lmax}
\small
\setlength{\tabcolsep}{3pt}
\begin{tabular}{ccccccc}
\hline
$\lambda_q$ & $P_{\mathrm{in}}$ & Fixed & 1D & 2D & 2D$^*$ & 3D \\
(nm) & (mW) & & & & & \\
\hline
1548 & 0.1 & 149 & 162 & 177 & 180 & 181 \\
1548 & 0.5 & 116 & 129 & 145 & 147 & 147 \\
1548 & 1   & 101 & 114 & 130 & 131 & 132 \\
1548 & 5   & 63  & 77  & 94  & 95  & 95  \\
1548 & 10  & 45  & 59  & 77  & 79  & 79  \\
\hline
1310 & 0.1 & 102 & 109 & 118 & 146 & 147 \\
1310 & 0.5 & 89  & 96  & 105 & 134 & 134 \\
1310 & 1   & 82  & 89  & 98  & 126 & 127 \\
1310 & 5   & 63  & 70  & 79  & 107 & 108 \\
1310 & 10  & 54  & 61  & 70  & 99  & 99  \\
\hline
\end{tabular}
\end{table}

The results presented in Table~\ref{tab:comparative_lmax} indicate that optimization of the QKD system parameters increases the maximum transmission distance for both considered quantum-channel wavelengths. Three-dimensional optimization increases the mean maximum transmission distance, averaged over the five considered classical launch powers, by 33.8\% and 57.7\% for 1548~nm and 1310~nm, respectively, compared with the fixed-parameter configuration.

The selection of the spectral filter bandwidth in the 2D$^*$ method provides a particularly significant improvement for the 1310~nm channel, extending the transmission distance by 28--29~km compared with standard 2D optimization. Full 3D optimization increases the maximum transmission distance by only 0--1~km compared with the 2D$^*$ method, while providing an additional improvement in the secret-key yield, particularly for the 1548~nm channel. For the 1310~nm channel, the differences between the 2D$^*$ and 3D methods are negligible, indicating the effectiveness of an appropriate selection of the fixed spectral filter bandwidth.

\subsection{Maximum classical launch power and quantum transmission distance}
\label{subsec:max_power_distance}

In the next stage, the maximum allowable classical launch power $P_{\max}$ and the maximum quantum transmission distance $L_{\max}$ were investigated using two- and three-dimensional optimization. The one-dimensional optimization was omitted because the imposed condition $p_d=0.99$ restricts the independent adjustment of spectral and temporal parameters. The aim of this analysis was to determine the conditions under which quantum and classical transmission can coexist in the same optical fiber, taking into account the influence of inter-channel isolation. Six crosstalk coefficients were considered:

\begin{equation}
\xi\in
\left\{
10^{-4},10^{-6},10^{-8},
10^{-9},10^{-10},10^{-12}
\right\}.
\label{eq:max_power_crosstalk_values}
\end{equation}

According to Eq.~\eqref{eq:qkd_crosstalk_isolation}, these values correspond to inter-channel isolation levels ranging from 40 to 120 dB. The considered range covers configurations characterized by weak to very high inter-channel isolation. Equal crosstalk coefficients were assumed for both directions of classical transmission.

The main parameters used in the $P_{\max}$ and $L_{\max}$ analyses are summarized in Table~\ref{tab:max_power_distance_parameters}. The remaining model parameters were kept consistent with the assumptions presented at the beginning of this section.

\begin{table}[htbp]
\centering
\caption{Parameters used in the $P_{\max}$ and $L_{\max}$ analyses.}
\label{tab:max_power_distance_parameters}
\footnotesize
\setlength{\tabcolsep}{3pt}
\renewcommand{\arraystretch}{1.2}
\begin{tabular}{lcc}
\hline
Parameter & 2D optimization & 3D optimization \\
\hline

Photon bandwidth (GHz)
& 0.159--1264
& 0.159--1264 \\

Detection window (ps)
& 1--1000
& 1--1000 \\

Filter for $P_{\max}$ (GHz)
& \shortstack{100 (1548 nm)\\1000 (1310 nm)}
& 1--1200 \\

Filter for $L_{\max}$ (GHz)
& \shortstack{100 (1548 nm)\\1000 (1310 nm)}
& 1--1200 \\

\hline
\end{tabular}
\end{table}

\subsubsection{Maximum classical launch power}
\label{subsec:max_power}

The maximum allowable classical launch power $P_{\max}$ was determined as the highest input power for which a positive secret-key yield could be obtained after optimization of the quantum transmission parameters.

In the two-dimensional optimization, the secret-key yield was maximized with respect to the photon spectral width $\sigma$ and the detection window duration $\tau$, while the Gaussian filter bandwidth remained fixed. The filter bandwidths were selected based on the maximum transmission distances presented in Tables~\ref{tab:qkd-lmax-1548} and~\ref{tab:qkd-lmax-1310}, while also taking into account the corresponding secret key yields. In the three-dimensional optimization, the filter-width parameter $\sigma_f$ was additionally optimized.

The maximum allowable classical launch power was defined as

\begin{equation}
\begin{aligned}
P_{\max}^{(j)}(L,\xi)
&=\sup\Bigl\{
P_{\mathrm{in}}\in(0,10^8\,\mathrm{mW}]:\\
&\qquad
K_{\mathrm{opt}}^{(j)}
(L,P_{\mathrm{in}},\xi)>0
\Bigr\},
\end{aligned}
\label{eq:max_classical_power}
\end{equation}

where $j\in\{\mathrm{2D},\mathrm{3D}\}$ denotes the optimization approach.

\begin{figure}[htbp]
    \centering
    \includegraphics[width=\linewidth]{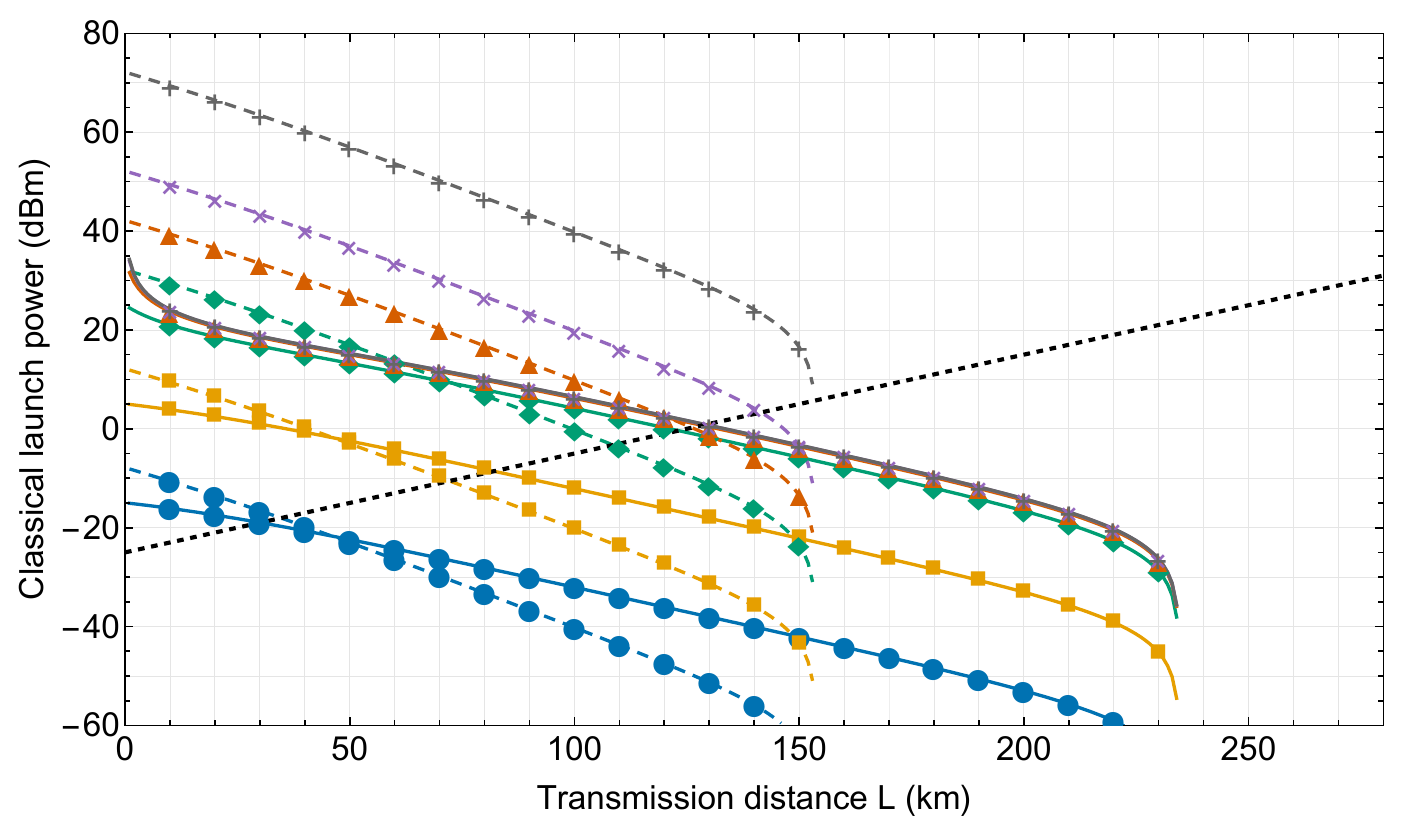}
    \caption{Maximum allowable classical launch power $P_{\max}$ as a function of fiber length $L$ following two-dimensional optimization. Solid and dashed lines correspond to quantum-channel wavelengths of 1548 nm and 1310 nm, respectively. Colors and markers indicate the crosstalk coefficients $\xi$: $10^{-4}$ (blue, circle), $10^{-6}$ (orange, square), $10^{-8}$ (bluish green, diamond), $10^{-9}$ (vermilion, triangle), $10^{-10}$ (purple, cross), and $10^{-12}$ (gray, plus). The black dashed line represents the minimum classical launch power required to satisfy the receiver sensitivity. The coexistence region lies above this limit and below the corresponding $P_{\max}$ curve.}
    \label{fig:max_power_2d}
\end{figure}

\begin{figure}[htbp]
    \centering
    \includegraphics[width=\linewidth]{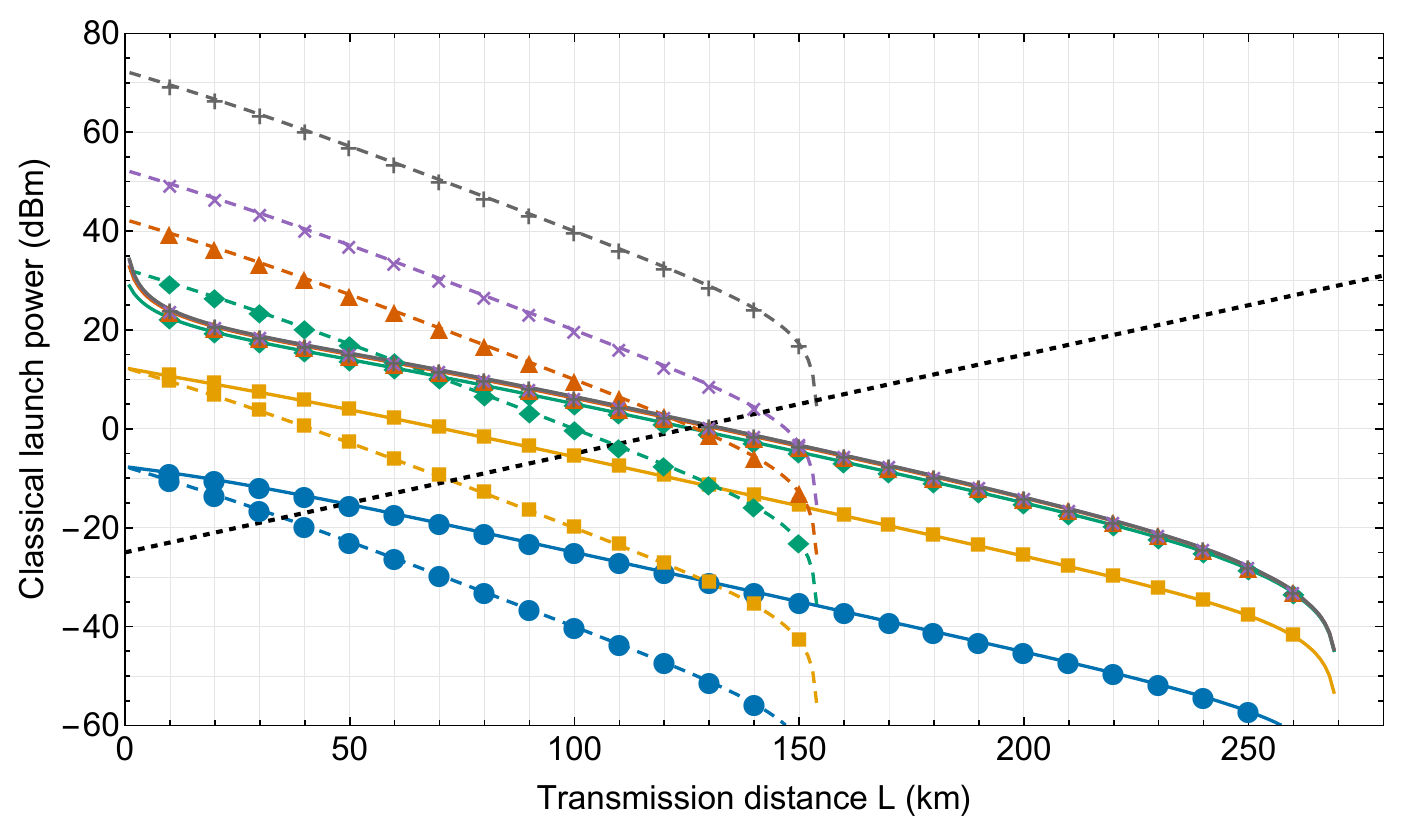}
    \caption{Maximum allowable classical launch power $P_{\max}$ as a function of fiber length $L$ following three-dimensional optimization. Solid and dashed lines correspond to quantum-channel wavelengths of 1548 nm and 1310 nm, respectively. Colors and markers indicate the crosstalk coefficients $\xi$: $10^{-4}$ (blue, circle), $10^{-6}$ (orange, square), $10^{-8}$ (bluish green, diamond), $10^{-9}$ (vermilion, triangle), $10^{-10}$ (purple, cross), and $10^{-12}$ (gray, plus). The black dashed line represents the minimum classical launch power required to satisfy the receiver sensitivity. The coexistence region lies above this limit and below the corresponding $P_{\max}$ curve.}
    \label{fig:max_power_3d}
\end{figure}

Figures~\ref{fig:max_power_2d} and~\ref{fig:max_power_3d} present the maximum allowable classical launch power as a function of fiber length for both quantum-channel configurations and the six considered crosstalk coefficients, obtained using two- and three-dimensional optimization, respectively.

An additional constraint was imposed by the classical receiver sensitivity of $-25$ dBm at 1550 nm, as specified for a commercial optical transceiver \cite{FS10GZRC55}. The coexistence of quantum and classical transmission is therefore possible in the region above the minimum launch power required by the classical receiver and below the maximum allowable power imposed by the QKD system.

\subsubsection{Maximum quantum transmission distance}
\label{subsec:max_distance}

In the next stage, the maximum quantum transmission distance $L_{\max}$ was determined as a function of the classical launch power $P_{\mathrm{in}}$. The calculations were performed for both quantum-channel configurations and the six considered crosstalk coefficients using two- and three-dimensional optimization.

The maximum quantum transmission distance was defined as the largest analyzed fiber length for which the optimized secret-key yield remained positive:

\begin{equation}
\begin{aligned}
L_{\max}^{(j)}(P_{\mathrm{in}},\xi)
&=\max\Bigl\{
L\in\mathcal{L}:\\
&\qquad
K_{\mathrm{opt}}^{(j)}
(L,P_{\mathrm{in}},\xi)>0
\Bigr\},
\end{aligned}
\label{eq:max_quantum_distance}
\end{equation}

where $\mathcal{L}$ denotes the set of analyzed fiber lengths and $j\in\{\mathrm{2D},\mathrm{3D}\}$ specifies the optimization approach.

As in the maximum classical launch power analysis, an additional constraint was imposed by the minimum received power required for classical transmission.

\begin{figure}[htbp]
    \centering
    \includegraphics[width=\linewidth]{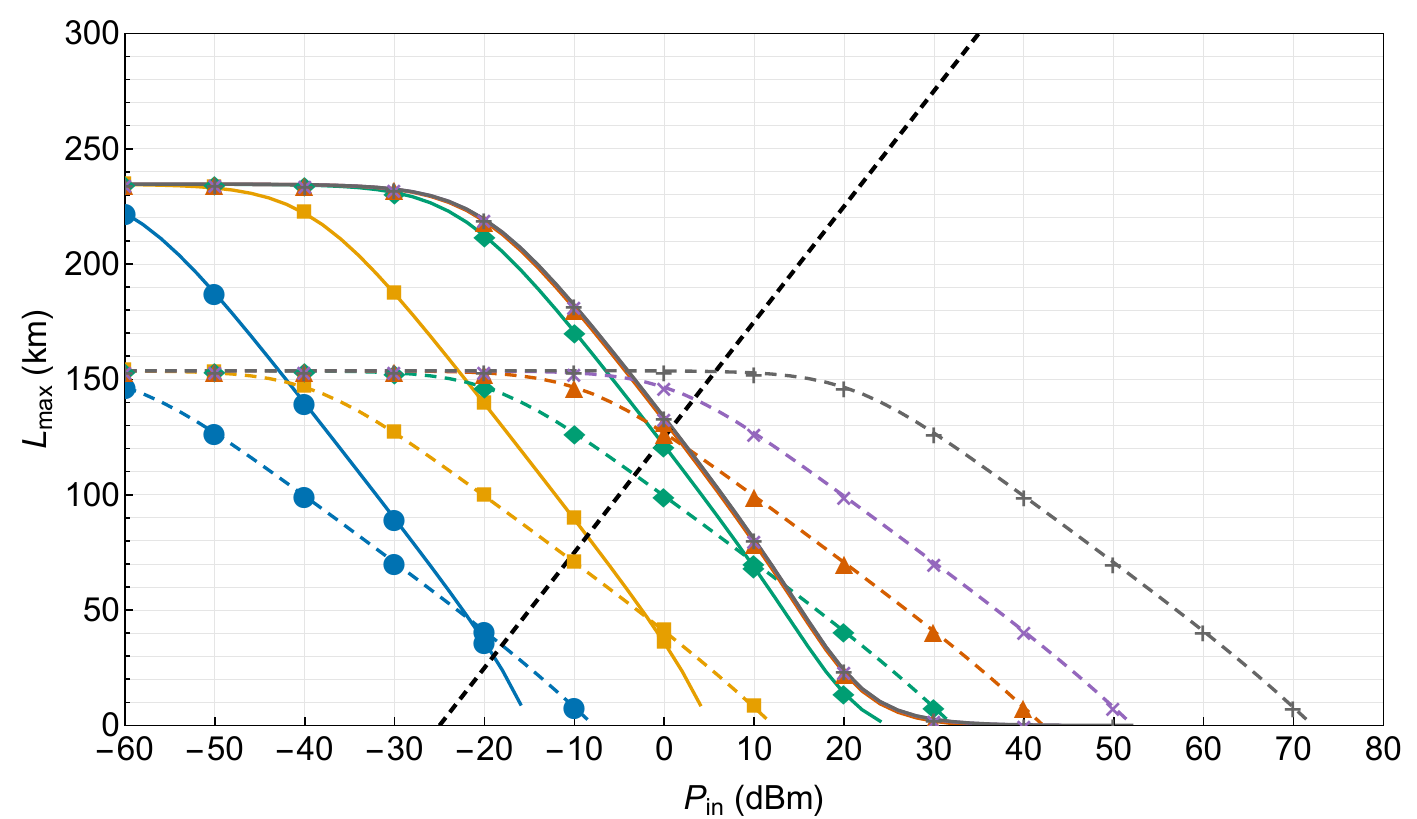}
    \caption{Maximum QKD transmission distance $L_{\max}$ as a function of classical launch power $P_{\mathrm{in}}$ following two-dimensional optimization. Solid and dashed lines correspond to quantum-channel wavelengths of 1548 nm and 1310 nm, respectively. Colors and markers indicate the crosstalk coefficients $\xi$: $10^{-4}$ (blue, circle), $10^{-6}$ (orange, square), $10^{-8}$ (bluish green, diamond), $10^{-9}$ (vermilion, triangle), $10^{-10}$ (purple, cross), and $10^{-12}$ (gray, plus). The black dashed line represents the maximum distance permitted by a classical receiver sensitivity. The coexistence region lies below both corresponding distance limits.}
    \label{fig:lmax_2d}
\end{figure}

\begin{figure}[htbp]
    \centering
   \includegraphics[width=\linewidth]{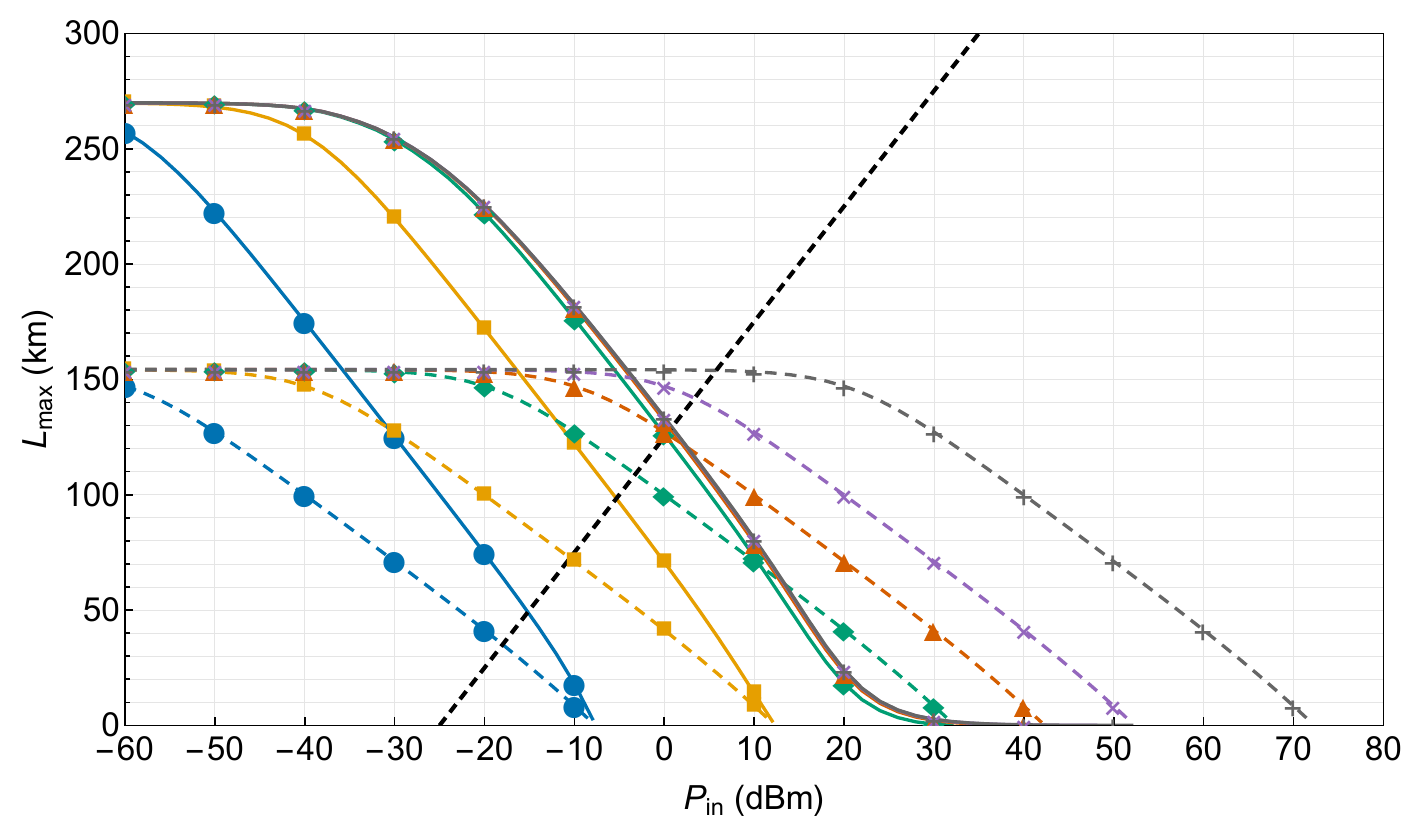}
    \caption{Maximum QKD transmission distance $L_{\max}$ as a function of classical launch power $P_{\mathrm{in}}$ following three-dimensional optimization. Solid and dashed lines correspond to quantum-channel wavelengths of 1548 nm and 1310 nm, respectively. Colors and markers indicate the crosstalk coefficients $\xi$: $10^{-4}$ (blue, circle), $10^{-6}$ (orange, square), $10^{-8}$ (bluish green, diamond), $10^{-9}$ (vermilion, triangle), $10^{-10}$ (purple, cross), and $10^{-12}$ (gray, plus). The black dashed line represents the maximum distance permitted by a classical receiver sensitivity. The coexistence region lies below both corresponding distance limits.}
    \label{fig:lmax_3d}
\end{figure}

Figures~\ref{fig:lmax_2d} and~\ref{fig:lmax_3d} present the maximum quantum transmission distance as a function of classical launch power for two- and three-dimensional optimization, respectively. The coexistence region lies below both the QKD transmission distance limit and the distance limit imposed by the classical receiver sensitivity.

The results presented in Figs.~\ref{fig:max_power_2d}--\ref{fig:lmax_3d} indicate that the maximum allowable classical launch power $P_{\max}$ decreases with increasing fiber length and crosstalk coefficient $\xi$. For the 1548~nm channel, the $P_{\max}$ curves converge at sufficiently low crosstalk coefficients due to the dominant contribution of Raman scattering. For the 1310~nm channel, for which Raman noise is neglected in the adopted model, reducing the crosstalk coefficient allows a further increase in the allowable classical launch power.

Three-dimensional optimization increases the maximum allowable classical launch power by several decibels compared with 2D optimization for the 1548~nm channel under crosstalk-dominated conditions. This corresponds to a severalfold increase in the allowable power. At sufficiently low classical launch powers, the maximum transmission distance increases from approximately 234 to 270~km, corresponding to an improvement of 15.4\%. For the 1310~nm channel, the differences between the two optimization methods are negligible, with a limiting transmission distance of approximately 154~km.

The intersections of the curves with the line representing the classical receiver sensitivity constraint determine the maximum distance for simultaneous classical and quantum transmission. The results indicate that full 3D optimization extends the range of feasible coexistence conditions, particularly for the 1548~nm quantum channel.

It should be noted that the considered range of classical launch powers extends beyond the typical operating conditions of fiber-optic communication systems. This broad range was adopted to determine the theoretical limits of coexistence between quantum and classical transmission within the framework of the adopted model. In practice, the maximum classical launch power is further constrained by transmitter specifications, nonlinear propagation effects in the optical fiber, and the power-handling limits of optical components.

\section{Discussion}\label{discussion}

The results indicate that the effectiveness of secret-key generation depends on the mutual adjustment of the spectral and temporal parameters of the QKD system. Increasing the photon spectral width allows the detection window duration to be reduced, thereby decreasing the number of background counts. However, excessive shortening of the detection window reduces the probability of detecting the signal photon. A similar trade-off arises when selecting the optical filter bandwidth. A narrower filter suppresses Raman noise but simultaneously reduces the signal-photon transmission probability and increases the uncertainty in its arrival time, limiting the use of short detection windows. The effectiveness of combining spectral and temporal filtering to mitigate Raman noise in QKD systems coexisting with classical transmission has also been demonstrated in previous studies \cite{eraerds2010quantum,Dynes2016}. However, the relationships discussed above indicate that independent selection of individual parameters may not provide the maximum secret-key yield, justifying their joint optimization.

The differences in the results obtained for the two quantum channels arise primarily from differences in fiber attenuation and the impact of Raman scattering. Lower fiber attenuation at 1548~nm favors longer transmission distances and higher secret-key yields. In contrast, neglecting Raman noise in the 1310~nm channel eliminates the need to restrict the optical filter bandwidth to suppress this noise contribution. The use of a wider optical filter increases the signal-photon transmission probability and enables the use of shorter detection windows, thereby reducing the number of background counts. This explains why the filter-width parameter reaches the upper bound of the optimization range in the 3D optimization for this channel. 

For both quantum channels, the initial increase in the optimal photon spectral width observed in the 3D optimization is associated with a reduction in the detection window duration. Increasing the photon spectral width allows the detection window duration to be reduced while maintaining a high value of $p_d$, thereby reducing the number of background counts. Once the detection window duration reaches its lower bound, the subsequent behavior of the optimal photon spectral width depends on the optical filter bandwidth. For the 1310~nm channel, the filter-width parameter remains at the upper bound of the optimization range. With fixed values of $\sigma_f$ and $\tau$, varying the photon spectral width affects only the signal-photon detection probability without altering the background detection statistics. Under these conditions, maximizing the secret-key yield with respect to the photon spectral width reduces to maximizing the product $p_f p_d$. Increasing the photon spectral width beyond its optimal value reduces the probability of photon transmission through the filter, $p_f$, and this reduction is not compensated for by the increase in the probability of photon arrival within the detection window, $p_d$. Since the position of the maximum of the product $p_f p_d$ for fixed values of $\sigma_f$ and $\tau$ is independent of fiber length and classical launch power, the optimal photon spectral width remains constant in the regime of positive secret-key yield. In contrast, for the 1548~nm channel, once the detection window duration reaches its lower bound, the number of background counts originating from Raman scattering can be further reduced by decreasing the optical filter bandwidth. Narrowing the filter bandwidth shifts the maximum of the product $p_f p_d$ toward smaller values of the photon spectral width. This explains the observed decrease in the optimal photon spectral width with increasing fiber length for this channel.

Under most investigated conditions, the benefits of reduced background noise do not fully compensate for the higher fiber attenuation at 1310~nm compared with the 1548~nm channel. Similar observations have been reported in previous studies, which demonstrated that the benefits of reduced Raman noise in the O-band may be offset by higher fiber attenuation \cite{eraerds2010quantum,lasota2025quantum}. In both configurations, inter-channel crosstalk remains an important factor limiting the secret-key yield.

Increasing the number of independently optimized parameters allows the QKD system to be better adapted to varying transmission conditions. In the approach presented by Lasota et al. \cite{lasota2025quantum}, the photon spectral width was optimized with a fixed optical filter bandwidth and a detection window duration determined by imposing the condition $p_d=0.99$. Removing this constraint in the 2D optimization enables a further reduction in the number of background counts at the expense of a lower signal-photon detection probability, resulting in a higher secret-key yield. The minor differences between the results of 2D$^*$ and 3D optimization indicate that, for the five considered classical launch powers, an appropriate selection of a fixed filter bandwidth provides performance comparable to that of full 3D optimization. However, the benefits of independently optimizing all three parameters become more pronounced in the $P_{\max}$ and $L_{\max}$ analyses, which cover a broader range of classical launch powers and crosstalk coefficients. This is particularly evident for the 1548~nm channel, for which the optimal filter bandwidth strongly depends on the relative contributions of the individual noise components. 

The results of the $P_{\max}$ and $L_{\max}$ analyses indicate that the benefits of increasing inter-channel isolation depend on the relative contributions of the individual noise components. For the 1548~nm channel, Raman noise becomes the dominant optical noise component at low crosstalk coefficients, explaining the convergence of the $P_{\max}$ curves. In contrast, for the 1310~nm channel, where Raman noise is neglected, further improvements in inter-channel isolation allow the maximum allowable classical launch power to be increased. The convergence of the $L_{\max}$ curves at sufficiently low classical launch powers results from the dominant contribution of detector dark counts to the background noise. Under these conditions, the maximum quantum transmission distance depends on fiber attenuation, detector parameters, and the selection of spectral and temporal parameters of the QKD system. The longer limiting transmission distance for the 1548~nm channel results from lower fiber attenuation, while its further extension through 3D optimization is enabled by increasing the optical filter bandwidth. From the perspective of quantum and classical transmission coexistence, an important consideration is the relationship between the minimum classical launch power determined by the classical receiver sensitivity and the maximum allowable power imposed by the requirement of a positive secret-key yield.

In the presented analyses, fiber chromatic dispersion, detector timing jitter, and hardware limitations on the minimum detection window duration were neglected. The model also assumes single-photon emission without accounting for the imperfections of practical photon sources, independence of the inter-channel crosstalk coefficient from the optical filter bandwidth, and negligible Raman noise in the 1310~nm channel. Incorporating these factors should constitute the next stage of research, enabling a more accurate assessment of the feasibility of quantum and classical transmission coexistence in practical optical fiber systems.

\section{Conclusions}\label{conclusions}

This work investigated the impact of spectral and temporal parameter optimization in QKD systems on the feasibility of quantum and classical transmission coexistence within a single optical fiber. The analyses were performed for quantum-channel wavelengths of 1548~nm and 1310~nm, considering the photon spectral width, optical filter bandwidth, and detection window duration as optimization parameters. The results demonstrated that increasing the number of independently optimized parameters not only extends the maximum transmission distance but also improves the secret-key yield for given fiber lengths and classical launch powers. Compared with the fixed-parameter configuration, 3D optimization increased the mean maximum transmission distance, averaged over the five considered classical launch powers, by 33.8\% and 57.7\% for the 1548~nm and 1310~nm channels, respectively.

It was also demonstrated that an appropriate selection of a fixed optical filter bandwidth provides performance comparable to that of full 3D optimization, particularly for the 1310~nm channel. Despite the minor differences in maximum transmission distance between 2D$^*$ and 3D optimization, full optimization provides a further improvement in the secret-key yield, particularly for the 1548~nm channel. Moreover, over a broader range of classical launch powers and inter-channel isolation levels, 3D optimization enables a severalfold increase in the theoretical maximum allowable classical launch power under crosstalk-dominated conditions and extends the limiting quantum transmission distance from approximately 234 to 270~km for the 1548~nm channel at sufficiently low classical launch powers. The obtained results indicate that appropriate selection of the quantum-channel wavelength, inter-channel isolation, and spectral and temporal parameters of the QKD system can significantly extend the potential coexistence region for quantum and classical transmission. The presented approach may serve as a basis for designing QKD systems that utilize existing optical fiber infrastructure.

\section*{Acknowledgments}
This research received no specific grant from any funding agency in the public, commercial, or not-for-profit sectors.

\section*{Data Availability}
The data supporting the findings of this study are available from the author upon reasonable request.

\section*{Conflicts of Interest}
The authors declare no conflicts of interest.

\bibliographystyle{apsrev4-2} \bibliography{references}

\end{document}